\PassOptionsToPackage{colorlinks}{hyperref}

\documentclass[aps,prd,preprint,superscriptaddress,nofootinbib,nobibnotes,longbibliography,11pt]{revtex4-2}

\usepackage[T1]{fontenc}
\usepackage{mathtools,amsmath,amsthm,amssymb}
\usepackage{calrsfs,dsfont,bbm,xcolor}
\usepackage{tikz,float}
\usetikzlibrary{shapes.geometric,arrows}
\tikzstyle{rect} = [draw,rectangle, fill=white!20, text width=3cm, text centered, minimum height = 1.5cm,scale=0.9]
\usepackage{url}
\DeclareMathAlphabet{\pazocal}{OMS}{zplm}{m}{n}
\usepackage{hyperref}
\hypersetup{
  colorlinks=true,
  citecolor=violet,
  linkcolor=black,
  urlcolor=black}

\begin{document}
\raggedbottom

\title{A simple form of the Kerr--Newman and Reissner--Nordstr\"{o}m black holes\\ accelerating in a Bertotti--Robinson field}

\author{Marco Astorino}
\email{marco.astorino@gmail.com}
\affiliation{Laboratorio Italiano di Fisica Teorica (LIFT), \\
Via Archimede 20, I-20129 Milano, Italy}

\author{Andrea Di Pinto}
\email{andrea.dipinto@mi.infn.it}
\affiliation{Dipartimento di Scienza e Alta Tecnologia (DISAT), Universit\`a degli Studi dell'Insubria, \\ Via Valleggio 11, I-22100 Como, Italy}
\affiliation{Istituto Nazionale di Fisica Nucleare (INFN), Sezione di Milano, \\ Via Celoria 16, I-20133 Milano, Italy}

\author{Hryhorii~Ovcharenko}
\email{hryhorii.ovcharenko@matfyz.cuni.cz}
\affiliation{Institute of Theoretical Physics, Faculty of Mathematics and Physics,
Charles University, Prague, V Hole{\v s}ovi{\v c}k{\' a}ch 2, 180 00 Prague 8, Czech Republic}

\author{Ji{\v r}{\'i} Podolsk{\'y}}
\email{jiri.podolsky@matfyz.cuni.cz}
\affiliation{Institute of Theoretical Physics, Faculty of Mathematics and Physics,
Charles University, Prague, V Hole{\v s}ovi{\v c}k{\' a}ch 2, 180 00 Prague 8, Czech Republic}

\author{Adriano Vigan\`{o}}
\email{adriano.vigano@mi.infn.it}
\affiliation{Istituto Nazionale di Fisica Nucleare (INFN), Sezione di Milano, \\ Via Celoria 16, I-20133 Milano, Italy}

\begin{abstract}
In this paper we present a novel, and remarkably simple, form of the solution of the Einstein--Maxwell equations that describes an accelerating, rotating and charged black hole immersed in an external
Bertotti--Robinson electromagnetic field. The main physical and geometrical properties of
this class are analyzed. In particular, we find that, in this new parametrization, the resulting temperature, entropy, mass, angular momentum and charge are exactly those of the usual Kerr--Newman black hole, without any modification arising from the external electromagnetic field. We also present a comprehensive description of all the possible black hole subcases contained in this family of solutions, which can be straightforwardly obtained by simply setting the corresponding physical parameter to zero.
This in particular results to the direct identification of the non-twisting Reissner--Nordstr\"{o}m black hole accelerating in a Bertotti--Robinson background. Regarding the relations with other representations, we identify this solution within the conformal-to-Carter Ovcharenko--Podolsk\'{y} class, we provide a direct connection of the non-twisting subcase to the Van den Bergh--Carminati class, and also to the Reissner--Nordstr\"{o}m black hole in a Bertotti--Robinson field found by Alekseev. 
\end{abstract}
\maketitle
\newpage
\tableofcontents
\hypersetup{urlcolor=blue,linkcolor=blue}

\section{Introduction}

Black holes are perhaps the most striking predictions of Einstein's general relativity:
they are regions of spacetime characterized by tremendously strong gravity, and their study proved to be a very fruitful way to understand the spacetime behavior.
It is now ascertained that black holes are not only theoretical pleasantries, but also true astrophysical entities, as confirmed by the first images of black hole shadows~\cite{EventHorizonTelescope:2019dse} and by the direct observation of gravitational waves by black hole coalescence~\cite{LIGOScientific:2016aoc}.

A particular interest, motivated by phenomenological observations, lies in black holes immersed in an external magnetic field:
accretion disks that surround black holes can sustain strong magnetic fields~\cite{Eatough:2013nva,You:2023dax}.
Models of this kind, have been constructed and studied in classic works~\cite{Bonnor:1954tis,Melvin:1963qx,Levi-Civita:2011ehb,Ernst:1976mzr,Ernst:1976bsr,Ernst:1976jxd},
whose background describes an external electromagnetic field with a cylindrical symmetry, called the Bonnor--Melvin universe.

On the other hand, recently, a new class of solutions representing black holes embedded in a spherically symmetric electromagnetic field, was discovered~\cite{Podolsky:2025tle,Ovcharenko:2025cpm,Ovcharenko:2026byw,Ovcharenko:2026tos}:
the background corresponds to the Bertotti--Robinson universe~\cite{Bertotti:1959pf,Robinson:1959ev}, whose geometry is the direct product $\mathrm{AdS}_2\times\mathbb{S}^2$.
In contrast with the various solutions describing black holes in the Bonnor--Melvin universe, which are of general Petrov type~$I$ \cite{Stephani:2003tm,Griffiths:2009dfa}, this new family of solutions are of Petrov type~$D$, as the usual Kerr--Newman black hole. However, while the Pleba\'{n}ski--Demia\'{n}ski~\cite{Plebanski:1976gy} class encompasses all type~$D$ solutions where the principal null directions (PNDs) of the Weyl tensor are fully aligned with those of the Faraday tensor, in this new general type~$D$ class they can also be non-aligned.

Being type~$D$ these solutions result more manageable with respect to those of Petrov type~$I$, and thus computations can be performed more easily.
For instance the presence of hidden symmetries allows, in these backgrounds, the variable separability for a number of equations, such as the massless Hamilton--Jacobi, Klein--Gordon and Dirac equations~\cite{Gray:2025lwy}, which are interesting both for theoretical and astrophysical applications.
These symmetry properties are relevant for the Kerr/CFT duality~\cite{Guica:2008mu,Compere:2012jk}, for describing geodesics and modeling the black hole shadow~\cite{Wan:2026bkb}, for studying the perturbations~\cite{Gray:2026rzu}, just to cite a few.

Despite these new solutions results are particularly interesting, the current recent parametrization~\cite{Furugori:2026qbb} still presents some caveats and can thus be improved, since the various parameters are not always decoupled, which is particularly manifest for the acceleration and the black hole charge.
This issue leads to the difficulty of clearly recognizing some of the subcases of the solutions, in particular for what concerns the limit to the regular Reissner--Nordstr\"{o}m in a Bertotti--Robinson universe.
Moreover, it is still not fully clear the relation between the static charged Reissner--Nordstr\"{o}m subcase and the one presented by Alekseev in~\cite{Alekseev:2025czq}, which is also of Petrov type~$D$.

In this paper, we thus present in section~\ref{sec:general} an improved form of the accelerating, rotating and charged Kerr--Newman black hole immersed in an external electromagnetic Bertotti--Robinson field, such that all the parameters are decoupled and directly represent the physical quantities describing the spacetime, as studied in section~\ref{sec:properties}.

Furthermore, in section~\ref{sec:OP} we explicitly identify this solution within the Ovcharenko--Podolsk\'{y} class, in section~\ref{subsec:VdB-C} we prove that the static subclass is related to the one presented by Van den Bergh and
Carminati~\cite{VandenBergh:2020lvf} and, in section~\ref{subsec:alekseev}, that for a
particular range of the parameters it is diffeomorphic to the one found by
Alekseev~\cite{Alekseev:2025czq}.

\section{Accelerating Kerr--Newman--Bertotti--Robinson black holes}
\label{sec:general}
To set conventions, we begin by stating explicitly the Einstein--Maxwell equations adopted
throughout this paper:
\begin{equation}
R_{\mu\nu}-\frac{1}{2}R\,g_{\mu \nu}=2\Bigl(F_{\mu\sigma}F_{\nu}{}^{\sigma}-\frac{1}{4}\,g_{\mu\nu}F^2\Bigr) \,, \qquad
\nabla_\mu F^{\mu\nu}=0 \,, \label{EOM}
\end{equation}
where $F_{\mu \nu}=\partial_{\mu}A_{\nu}-\partial_{\nu}A_{\mu}$ is the Faraday tensor describing the electromagnetic field.

The new form of the metric and Maxwell field describing a Kerr--Newman black hole that is accelerating in a Bertotti--Robinson electromagnetic field is given by
\begin{subequations}
\label{solution}
\begin{align}
\label{metric}
{ds}^2 & = \frac{1}{\Omega^2} 
\biggl[-\frac{\Delta_r}{\rho^2}\,(F_{1}\,dt-F_{2}\,d\phi)^{2} +C_s^2\rho^2\biggl(\frac{{dr}^2}{\Delta_r}+\frac{{d\theta}^2}{\Delta_\theta}\biggr)
+\frac{\sin^2\theta\,\Delta_\theta}{\rho^2}\,(G_{1}\,dt-G_{2}\,d\phi)^{2}\biggr] \,, \\[2mm]
\begin{split}
\label{A-potential}
A_{\mu}dx^{\mu} & = \frac{\Omega_{,\theta} }{B\rho^2\sin\theta}(r\cos\gamma+a\cos\theta\sin\gamma) (F_1\, dt-F_2\, d\phi) +\frac{\sin\gamma}{B}(\Omega-1) d\phi \\
& \quad +\frac{\Omega_{,r}}{B\rho^2}(r\sin\gamma-a\cos\theta\cos\gamma) (G_1\, dt-G_2\, d\phi) -\frac{\alpha\cos\gamma}{B}\,(dt-a\,d\phi) \,,
\end{split}
\end{align}
\end{subequations}
with
\begin{subequations}
\label{functions-general-case}
\begin{align}
F_1 & = 1 \,, \qquad\quad
F_2(\theta) = a\sin^2\theta \,, \qquad\quad 
G_1 = a \,,  \qquad\quad
G_2(r) = r^2+a^2 \,, \\
\rho^2(r,\theta) & = r^2+a^2\cos^2\theta = F_1\,G_2-F_2\,G_1  \,, \\
\label{delta-r-general-case}
\Delta_r(r) &= (r^2-2mr+a^2+e^2)\bigl[1-(\alpha r - e B)^2+B^2(r^2-2mr+a^2+e^2)\bigr] \,, \\
\label{delta-theta-general-case}
\Delta_\theta(\theta) & = 1-B^2(m^2-a^2-e^2)-2(\alpha\,m-e B)\cos\theta+\bigl[(mB-\alpha e)^2+a^2(\alpha^2-B^2)\bigr]\cos^2\theta \,, \\
\label{Omega}
\Omega^2(r,\theta) & = \bigl[1-(\alpha r - eB)\cos\theta\bigr]^2 + B^2(r^2-2mr+a^2+e^2)\sin^2\theta \,, \\
\label{Cs}
C_s & = 1 - (\alpha r_+ - eB)^2 = \Omega(r_+,0)\,\Omega(r_+,\pi) \,,
\end{align}
\end{subequations}
where the constant $r_+=m+\sqrt{m^2-a^2-e^2}$ localizes the black hole horizon, as given by~\eqref{bh-horizons}.

As we will explain in more detail below, the physical meaning of the parameters is the following:
$m$ represents the black hole mass, $e$ is proportional the monopolar electro-magnetic charges of the black hole, $a$ is the rotation parameter related to the black hole angular momentum, $B$ is the value of the Bertotti--Robinson electromagnetic field, and $\gamma$ is an angle that represents the electromagnetic mixing.
Regarding the gauge constants of the vector potential $A_{\mu}$, we chose them in such a way as to obtain the usual finite subcases in the limit $B\to0$, while $C_s$ is a gauge constant that can in principle be set to any value,\footnote{The reason why we denote the gauge constant in front of the $\{dr,d\theta\}$ block of the metric~\eqref{metric} as $C^2_s$, instead of $C_f$ as is usually done in the literature, is that this choice simplifies the notation, since it avoids introducing additional square roots.
The relation between the two notations is simply $C_f=C_s^2$.}
and thus can be chosen, if needed, to remove the coordinate singularities without modifying the range of the azimuthal coordinate $\phi \in [0,2\pi)$.
The particular choice of $C_s$ as in equation~\eqref{Cs} is explained in section~\ref{sec:Cs}. Finally, the range of the polar angular coordinate ${\theta\in [0,\pi]}$ is determined by the zeros of the term $\sin^2\theta$ in \eqref{metric}, and can be further restricted by possible zeros of $\Delta_\theta$.

\section{Basic physical and geometrical properties}
\label{sec:properties}
We now discuss the basic physical properties of the solution and compute the main geometrical quantities.

\subsection{Weyl scalars and algebraic type}
The natural orthonormal tetrad for the metric is
\begin{align}
\label{frame}
\begin{split}
\mathbf{e}_0 & = \sqrt{\frac{\Omega^2}{\rho^2\Delta_r}} \bigl(G_2\,\partial_t + G_1\,\partial_\phi\bigr) \,, \qquad \qquad
\mathbf{e}_1 = \sqrt{\frac{\Omega^2\Delta_r}{\rho^2}} \frac{\partial_r}{C_s} \,, \\
\mathbf{e}_2 &=-\sqrt{\frac{\Omega^2\Delta_\theta}{\rho^2}} \frac{\partial_\theta}{C_s\sin\theta} \,, \qquad \qquad \qquad\;\,
\mathbf{e}_3 = \sqrt{\frac{\Omega^2}{\rho^2\Delta_\theta}} \bigl(F_2\,\partial_t + F_1\,\partial_\phi\bigr) \,.
\end{split}
\end{align}
The corresponding null tetrad $\mathbf{k} = \frac{\mathbf{e}_0+\mathbf{e}_1}{\sqrt{2}},\,
\mathbf{l} = \frac{\mathbf{e}_0-\mathbf{e}_1}{\sqrt{2}},\,
\mathbf{m} = \frac{\mathbf{e}_3+i\mathbf{e}_2}{\sqrt{2}}$ is therefore
\begin{align}
\begin{split}
\mathbf{k} &= \sqrt{\frac{\Omega^2}{2\rho^2\Delta_r}} \biggl(G_2\,\partial_t + G_1\,\partial_\phi+\frac{\Delta_r}{C_s} \,\partial_r\biggr) \,,\quad \quad\,\,\,\,\,\,
\mathbf{l} = \sqrt{\frac{\Omega^2}{2\rho^2\Delta_r}} \biggl(G_2\,\partial_t + G_1\,\partial_\phi-\frac{\Delta_r}{C_s}\, \partial_r\biggr) \,,\\
\mathbf{m} &= \sqrt{\frac{\Omega^2}{2\rho^2\Delta_\theta}} \biggl(F_2\,\partial_t + F_1\,\partial_\phi-i\frac{\Delta_\theta}{C_s}\frac{\partial_\theta}{\sin\theta}\biggr) \,,\,\quad\,
\mathbf{\bar{m}} = \sqrt{\frac{\Omega^2}{2\rho^2\Delta_\theta}} \biggl(F_2\,\partial_t + F_1\,\partial_\phi+i\frac{\Delta_\theta}{C_s}\frac{\partial_\theta}{\sin\theta}\biggr) \,,
\end{split}
\end{align}
from which we immediately find that the solution is type~$D$.
Indeed
$\Psi_0=\Psi_1=\Psi_3=\Psi_4=0$, while
\begin{equation}
\label{psi2}
\Psi_2 = \frac{\Omega^2(r-i a \cos\theta)^3}{12C_s^2\rho^2}
\biggl\{ \partial_r^2\biggl(\frac{\Delta_r}{(r-i a \cos\theta)^3}\biggr)
+ \frac{1}{\sin\theta} \partial_\theta
\biggl[ \frac{1}{\sin\theta} \partial_\theta
\biggl(\frac{\sin^2\theta\Delta_\theta}{(r-i a \cos\theta)^3}\biggr) \biggr]
\biggr\}.
\end{equation}
This confirms that $\mathbf{k}$ and $\mathbf{l}$ are the principal null directions (PNDs), so the spacetime is of Petrov type~$D$.
As it is known, $\Psi_2$ represents the non-radiative part of the gravitational field:
the real part of $\Psi_2$ gives the tidal stretching along $\mathbf{e}_1$, while its imaginary part gives the rotation (it is indeed proportional to $a$).

The Maxwell scalars are
\begin{subequations}
\begin{align}
\Phi_0 & = \Phi_2 = \frac{\Omega^2}{2BC_s\rho^2}
\biggl[ \sqrt{\frac{\Delta_r}{\Delta_\theta}} \frac{\Omega_{,rr}}{\sin\theta} (a\cos\theta\cos\gamma-r\sin\gamma)
+ i \sqrt{\frac{\Delta_\theta}{\Delta_r}} \partial_\theta \biggl(\frac{\Omega_{,\theta}}{\sin\theta}\biggr) (r\cos\gamma+a\cos\theta\sin\gamma) \biggr] \,, \\
\Phi_1 & = \frac{e^{-i\gamma}\Omega^2}{2BC_s\sin\theta}
\biggl[ \partial_\theta \biggl(\frac{\Omega_{,r}}{(r-ia\cos\theta)}\biggr) - \frac{\Omega_{,\theta}}{(r-ia\cos\theta)^2} \biggr] \,.
\end{align}
\end{subequations}
Here $\Phi_1$ represents the Coulomb (longitudinal) part, while $\Phi_0$ and $\Phi_2$ give the transverse part of the electromagnetic field.
The field is non-null ($\Phi_1^2\neq\Phi_0\Phi_2$) and $\Phi_0=\Phi_2$ means that the transverse electromagnetic field components measured along the two opposing null directions ($\mathbf{k}$ and $\mathbf{l}$) are equal in amplitude and phase.
This implies that there is no electromagnetic radiation, as expected.

Note that, under the gauge transformation that keeps the directions of $\mathbf{k}$ and $\mathbf{l}$ fixed, $\Phi_1$ and $\Psi_2$ are unchanged, while $\Phi_0$ and $\Phi_2$ are rotated.
Thus the invariant data is that $\Phi_0\Phi_2\neq0$:
this implies that neither gravitational PND is an electromagnetic PND, so the field is fully non-aligned.

We can measure the misalignment by introducing the quantity
\begin{equation}
\chi = \frac{\Phi_0\Phi_2}{\Phi_1^2}
= \frac{4\zeta}{(1+\zeta)^2} \,,
\end{equation}
where $\zeta\coloneqq K_+/K_-$ and $K_\pm$ give the Maxwell PNDs~\cite{Griffiths:2009dfa}.\footnote{The Maxwell PNDs are the roots of $\Phi_0+2K\Phi_1+K^2\Phi_2=0$.}
From this expression, we see that the alignment occurs for $\chi\to0$, since a Maxwell PND sits on a Weyl PND:
for our solution, this corresponds to $B=0$, as expected, since in that case we go back to the Plebanski--Demianski family that we know to be aligned.
Departure from $\chi=0$ measures the misalignment, and in particular $\chi=1$ is the null field configuration.

\subsection{Infinities and horizons}

The conformal boundary, defined by ${\Omega=0}$, is determined by the simultaneous conditions $1-(\alpha r - e B)\cos\theta=0$ and ${\sin^2\theta=0}$.
For ${\alpha\neq0}$, these give two possible locations on the symmetry $z$-axis, $r=\frac{e B \pm 1}{\alpha}$ for $\cos\theta=\pm 1$, respectively.
The physical part of the spacetime is the region where the radial coordinate $r$ lies between these two values, that is, where $1-(\alpha r - e B)^2>0$.
For $\alpha>0$ this corresponds to $\frac{e B - 1}{\alpha}<r<\frac{e B + 1}{\alpha}$, while for $\alpha<0$ the two endpoints are exchanged, $\frac{e B + 1}{\alpha}<r<\frac{e B - 1}{\alpha}$.
Hence, if we want our chart to cover the region near $r=0$, we must require $|e B|<1$.
Under this condition, in the $r>0$ chart and for $\alpha>0$, the conformal boundary $\Omega=0$ is located at $r=\frac{e B+1}{\alpha}$ on the upper part of the symmetry $z$-axis, where $\cos\theta=1$, while for $\alpha<0$ it is located on the lower part, where $\cos\theta=-1$, at $r=\frac{e B-1}{\alpha}$.
In both cases, the boundary is pushed to spatial infinity, $r\to+\infty$, in the limit $\alpha \to 0$.

The position of the black horizons $r_{\pm}$ and of the acceleration horizons $r_{a\pm}$, if present, are given by the zeros of the function $\Delta_r$~\eqref{delta-r-general-case}.
In this factorized form we immediately have that they are given by
\begin{subequations}
\begin{align}
r_{\pm} & = m \pm\sqrt{m^2-a^2-e^2} \,, \label{bh-horizons}\\
r_{a\pm} & = \frac{ B (m B - \alpha e) \pm \sqrt{B^2( mB - \alpha e)^2 - (1 + a^2 B^2)(B^2 - \alpha^2)}}{B^2 - \alpha^2}  \,,
\end{align}
\end{subequations}
In particular we have that the black hole horizons~\eqref{bh-horizons} are for the same value of the radial coordinate as the usual Kerr--Newman black hole, and therefore the extremality condition $r_+=r_-$ is not modified by the presence of the Bertotti--Robinson field $B$ or of the acceleration $\alpha$, and is thus fulfilled for $m^2=a^2+e^2$. 

Finally, as can be seen by the Weyl scalar $\Psi_2$~\eqref{psi2}, the curvature singularity is found when $\rho^2=r^2+a^2\cos^2\theta=0$, which corresponds to the ring-like singularity of the usual Kerr--Newman black hole for $a\neq 0$, or to a point-like singularity in the static subcase $a = 0$.

\subsection{Ergoregions}

The ergoregion, namely the region outside the event horizon inside of which no observer can remain static, is delimited by the surface of infinite redshift, $g_{tt}=0$, called the ergosphere.
This boundary is located at $r=r_{\mathrm{e}}(\theta)$ determined by
\begin{equation}
\Delta_{r}(r_{\mathrm{e}}(\theta)) = a^{2}\sin^{2}\theta\,\Delta_\theta(\theta)\,,
\label{ergoregions-def}
\end{equation}
with $\Delta_{r}$ and $\Delta_{\theta}$ as in~\eqref{functions-general-case}. For $a=0$, the ergosphere coincides with the event horizon, and thus there is no ergoregion.
For $a\neq0$, by contrast, the standard expression for the Kerr--Newman black hole, namely $r_{e}(\theta)=m+\sqrt{m^2-e^2-a^2\cos^2\theta}$, no longer holds for $B\neq0$, although the ergosphere still ``touches'' the horizon at the poles $\theta=0$ and $\theta=\pi$.

\subsection{Electromagnetic charges and Dirac strings}
\label{sec:charges}
As mentioned above, the $e$ parameter correctly describes the black hole monopolar electric and magnetic charges, respectively
\begin{subequations}
\label{charges-general}
\begin{align}
\mathrm{Q}_{e} & = \frac{1}{8\pi}\oint_\Sigma F^{\mu\nu} d\Sigma_{\mu \nu} = e\, \cos\gamma \,, \label{Qe} \\
\mathrm{Q}_{m} & = \frac{1}{8\pi}\oint_\Sigma {}^\star F^{\mu\nu} d\Sigma_{\mu \nu} = e\, \sin\gamma \,, \label{Qm}
\end{align}
\end{subequations}
for any a closed spacelike two-surface $\Sigma$, outwardly oriented, that can be continuously deformed into the horizon $r = r_{+}$ without crossing the conformal boundary $\Omega=0$;
and where ${}^{\star}F^{\mu\nu}=\frac{1}{2\sqrt{-g}}\,\varepsilon^{\mu\nu\rho\sigma}F_{\rho\sigma}$ is the Hodge dual of the Faraday tensor, with the orientation fixed by $\varepsilon^{tr\theta\phi}=-1$.
Here we can see that the angle $\gamma$ not only determines whether the Bertotti--Robinson field is purely electric (for $\sin\gamma=0$), purely magnetic (for $\cos\gamma=0$), or in a mixed state between them ($\gamma \neq \frac{n \pi}{2},\, n \in \mathbb{Z}$);
but in the same measure it also characterizes the monopolar electromagnetic charge.

An important point is that, in this parametrization, the black hole charge is directly determined by the independent parameter $e$, and is thus not null in the $\alpha \to 0$ subcases as in~\cite{Ovcharenko:2025cpm,Ovcharenko:2026byw,Furugori:2026qbb}.
The choice of the gauge constants for $A_{\mu}$ as in~\eqref{A-potential} corresponds also to the fact that the presence of Dirac strings is entirely determined by the black hole magnetic charge~\eqref{Qm} since
\begin{subequations}
\begin{align}
\frac{1}{2}\Bigl[A_{\phi}\big\rvert_{\theta=0}-A_{\phi}\big\rvert_{\theta=\pi}\Bigr]& =\mathrm{Q}_m\,,\\
\frac{1}{2}\bigl[A_{\phi}\big\rvert_{\theta=0}+A_{\phi}\big\rvert_{\theta=\pi}\Bigr]& = 0\,,
\end{align}
\end{subequations}
while the electrostatic potential on the horizon $r_+$ is not modified by the presence of the external Bertotti--Robinson electromagnetic field
\begin{equation}
\Phi_{H} = -A_{\mu}\,\chi^{\mu}\Big\rvert_{r=r_+}=\mathrm{Q}_e\,\frac{r_+}{r_+^2+a^2} \,,
\end{equation}
where $\chi=\partial_t+\omega_H\,\partial_\phi$, while the angular velocity of the horizon $\omega_H$ is given in
equation~\eqref{angular-velocity}.

\subsection{Conical singularities}
For general values of the parameters the spacetime is affected by the presence of conical singularities along the $z$-axis. Indeed, by computing the ratio between the perimeter of a small
circle around the symmetry axis and its radius, for both $\theta=0$
and $\theta=\pi$, thus defined as ${\delta_0 = \lim_{\theta\to0} \frac{2\pi}{\theta} \sqrt{\frac{g_{\phi\phi}}{g_{\theta\theta}}}}$ and ${\delta_\pi = \lim_{\theta\to\pi} \frac{2\pi}{\pi-\theta} \sqrt{\frac{g_{\phi\phi}}{g_{\theta\theta}}}}$, we obtain
\begin{subequations}
\begin{align}
\label{conical-general}
\delta_0 & 
= \frac{2\pi}{C_s}\bigl[1-B^2(m^2-a^2-e^2)-2(\alpha\,m-e B)+(mB-\alpha e)^2+a^2(\alpha^2-B^2)\bigr] \,, \\
\delta_\pi & 
= \frac{2\pi}{C_s}\bigl[1-B^2(m^2-a^2-e^2)+2(\alpha\,m-e B)+(mB-\alpha e)^2+a^2(\alpha^2-B^2)\bigr] \,, 
\end{align}
\end{subequations}
implying
\begin{align}
\label{conical-difference}
&\delta_{\pi}-\delta_0=\frac{8\pi}{C_s}(\alpha\,m-eB)\,.
\end{align}
This is, in general, nonzero. But when ${\alpha\,m=eB}$, and the constant $C_s$ is chosen as in~\eqref{Cs}, that (if combined) result in $C_s = 1 - \frac{e^2}{m^2}B^2(m^2-a^2-e^2)$, the spacetime is free of conical singularities since the angular defect of the azimuthal coordinate $\phi$ becomes zero in \emph{both} halves of the symmetry $z$-axis
\begin{align}
2\pi-\delta_\pi = 0 = 2\pi-\delta_0\,. \label{conical-zero}
\end{align}
We observe that the balance condition $\alpha\,m=eB$ is nothing but the Newton's law, which states that the acceleration the black hole undergoes is due to the Lorentz force $eB$.
An interesting point is that, contrary to other cases known in the literature \cite{Ernst:1976jxd,Astorino:2016ybm}, here the Newton's law is not recovered in a weak field limit, but it is the exact result that follows from the regularity requirement.
This is surely due to the educated choice of the parametrization, nevertheless we can relate this to the Newtonian picture as follows.

In the absence of the hole, $m=a=e=0$, the metric close to $r=0$ reduces to
\begin{equation}
{ds}^2 \simeq -(1+2\alpha r\cos\theta) {dt}^2 + (1+2\alpha r\cos\theta) {dr}^2 + r^2 {d\theta}^2 + r^2\sin^2\theta\, {d\phi}^2 \,,
\end{equation}
while the Maxwell potential is
\begin{equation}
A \simeq B\, r \cos\theta \cos\gamma \,dt - \frac{1}{2} B\, r^2 \sin^2\theta \sin\gamma\,d\phi \,.
\end{equation}
We choose an observer whose normalized four-velocity is $\mathbf{u}=(1+2\alpha r\cos\theta)^{-\frac{1}{2}}\partial_t$, and compute its acceleration by means of the geodesic equation $a^\mu = -\Gamma^\mu_{\;\;\nu\rho} u^\nu u^\rho$, so
\begin{equation}
\mathbf{a} = \frac{\alpha \cos\theta}{(1+2\alpha r\cos\theta)^2}\partial_r
+ \frac{\alpha \sin^2\theta}{r(1+2\alpha r\cos\theta)}\partial_\theta \,,
\end{equation}
whose norm squared is $a^\mu a_\mu=\alpha^2$ at $r=0$.
Thus, the parameter $\alpha$ is the actual acceleration experienced by the worldline $r=0$.
Our picture is that the black hole follows the test particle worldline.

Moreover, from the potential expansion for small parameter $B$, we read the electric field ${\mathrm{B}_{e}=B\cos\gamma}$ and the magnetic field ${\mathrm{B}_{m}=B\sin\gamma}$.
In our solution, the charge and the field always point in the same direction in the ``electromagnetic plane'', so that a dyon feels, for generic $\gamma$, the force
\begin{equation}
\mathrm{F} = \mathrm{Q}_{e}\, \mathrm{B}_{e} + \mathrm{Q}_{m}\,\mathrm{B}_{m} = eB \,,
\end{equation}
that we obtained using the explicit expression for the electric and magnetic charge.
From this, we see that $eB$ is really the Newtonian force experienced by the hole, that in the weak-field limit can be interpreted as the test particle sitting on the worldline $r=0$.

\subsection{Geometrical significance of the gauge constant \texorpdfstring{$C_s$}{Cs}, and main geometrical quantities}
\label{sec:Cs}

The factor $C_s$ is not only a convenient way to take advantage of the gauge freedom we have at our disposal, but it has also a clear geometrical meaning, that make it more advisable than allowing the coordinate $\phi$ to take values in a range other than $[0,2\pi)$.

The area of the black hole is computed, as it is known, by
\begin{equation}
\mathrm{A} = \int_0^{2\pi} d\phi \int_0^\pi d\theta \sqrt{g_{\theta\theta}\,g_{\phi\phi}} \big|_{r=r_+}
= 2\pi C_s\, (r_+^2+a^2) \int_0^\pi \frac{\sin\theta\, d\theta}{\Omega^2(r_+,\theta)} \,,
\end{equation}
being $\Delta_r(r_+)=0$.
So we see that $C_s$ quantifies the departure from sphericity of the horizon:
it is the weight of the factor $\int_0^\pi \frac{\sin\theta d\theta}{\Omega^2(r_+,\theta)}$ and if it is chosen in such a way that
\begin{equation}
C_s^{-1} = \frac{1}{2} \int_0^\pi \frac{\sin\theta \,d\theta}{\Omega^2(r_+,\theta)} \,,
\end{equation}
then the area of the horizon will be the area of the sphere.
It turns out that the choice~\eqref{Cs} coincides precisely with such a requirement, indeed
\begin{equation}
\int_0^\pi \frac{\sin\theta\, d\theta}{\Omega^2(r_+,\theta)} = \frac{2}{\Omega(r_+,0)\Omega(r_+,\pi)} \,,
\end{equation}
and the horizon area is simply given by
\begin{equation}
\mathrm{A} = 4\pi (r_+^2+a^2) \,.
\end{equation}
Quite surprisingly, this particular choice of $C_s=\Omega(r_+,0)\Omega(r_+,\pi)$~\eqref{Cs}, not only results in the black hole area, and thus entropy ${\mathrm{S}=\frac{1}{4}\mathrm{A}}$, being unaffected by the presence of the Bertotti--Robinson field, and also in the removal of conical singularities for the ${\alpha\,m = e B}$ subcase~\eqref{conical-zero}.
But also, in the same surface gravity of the horizon $\kappa$, hence the temperature ${\mathrm{T}=\frac{1}{2\pi}\kappa}$, and the same angular velocity of the horizon $\omega_H$ as for the
standard Kerr--Newman black hole:
\begin{subequations}
\begin{align}
\kappa &= \sqrt{-\frac{1}{2} \nabla_{\mu}\chi_{\nu}\nabla^{\mu}\chi^{\nu}}\Bigg\rvert_{r=r_+} \!=\frac{1}{2}\frac{r_+-r_-}{r^2_{+}+a^2}  \,, \\
\omega_{H} & = -\frac{g_{t \phi}}{g_{\phi \phi}}\bigg\rvert_{r=r_+}= \frac{a}{r_+^2+a^2} \,, \label{angular-velocity}
\end{align}
\end{subequations}
where $\chi = \partial_t+\omega_H\, \partial_\phi$ is again the Killing vector that generates the event horizon.

\section{Identification of the spacetime in the general OP class}
\label{sec:OP}

The above class \eqref{solution}--\eqref{functions-general-case}  of accelerating Kerr--Newman--Bertotti--Robinson black holes can be directly obtained as a special subcase of the general family of OP solutions to the Einstein--Maxwell equations with a non-aligned electromagnetic field.
Such a  family of metrics was first presented in~\cite{Ovcharenko:2025cpm} in the compact conformal-to-Carter form as 
\begin{subequations}
\label{OP-solution}
\begin{align}
{ds}^2&=\frac{1}{\Omega^2}\biggl[
-\dfrac{Q}{\rho^2_{^{\rm OP}}}(d \eta-p^2 d\sigma)^2+\dfrac{\rho^2_{^{\rm OP}}}{Q}{d q}^2
+\dfrac{\rho^2_{^{\rm OP}}}{P} {d p}^2
+\dfrac{P}{\rho^2_{^{\rm OP}}}(d \eta+q^2  d\sigma)^2\biggr]\,, \label{OPmetric}\\
A_{\mu} dx^{\mu} &= \mathrm{Re}\biggl[
\frac{\Omega_{,q} - i\,\Omega_{,p}}{q + i\,p}\,\frac{d\eta}{2\bar{c}'}
+ \biggl(
\frac{q^{2}\,\Omega_{,q} + i\,p^{2}\,\Omega_{,p}}{q + i\,p} - \Omega
\biggr)\frac{d\sigma}{2\bar{c}'}
\biggr] \,, \label{OPpotential}
\end{align}
\end{subequations}
with
\begin{subequations}
\begin{align}
\rho_{^{\rm OP}}^2&=p^2+q^2, \label{rho_OP}\\     P&=\hat{a}_0+\hat{a}_1\,p+\hat{a}_2\,p^2+\hat{a}_3\,p^3+\hat{a}_4\,p^4, \label{p_exp_1}\\ Q&=\hat{b}_0+\hat{b}_1\,q+\hat{b}_2\,q^2+\hat{b}_3\,q^3+\hat{b}_4\,q^4, \label{q_exp_1}\\
\Omega^2&=\big(c_{00}+c_{01}q+c_{02}q^2\big)+\big(c_{10}+c_{11}q+c_{12}q^2\big)p+\big(c_{20}+c_{21}q+c_{22}q^2\big)p^2 ,\label{omega_exp_1}
\end{align}
\end{subequations}
where $\hat{a}_i, \hat{b}_i, c_{ij}$ are real constants, while $c'$ is the complex parameter characterizing the Maxwell field. All the Einstein--Maxwell field equations are satisfied if
\begin{subequations}
\begin{align}
\hat{a}_0&= \dfrac{4c_{00}c_{02}-c_{01}^2}{16 |c'|^2}\,,\\
\hat{a}_1&= \dfrac{-c_{11}c_{01}+2c_{02}c_{10}+2c_{00}c_{12}}{8|c'|^2}\,,\\
\hat{a}_2&=-\dfrac{c_{11}^2+4c_{02}^2-4c_{10}c_{12}+2c_{01}c_{21}-4c_{00}c_{22}}{16|c'|^2}\,,\label{a-hat-i}\\
\hat{a}_3&= \dfrac{-c_{11}c_{21}+2c_{22}c_{10}-2c_{02}c_{12}}{8|c'|^2}\,,\\
\hat{a}_4&=-\dfrac{4c_{02}c_{22}+c_{21}^2}{16|c'|^2}\,,
\end{align}
\end{subequations}
and
\begin{subequations}
\begin{align}
\hat{b}_0&= \dfrac{4c_{00}c_{02}+c_{10}^2}{16 |c'|^2}\,,\\
\hat{b}_1&=-\dfrac{-c_{11}c_{10}-2c_{02}c_{01}+2c_{00}c_{21}}{8 |c'|^2}\,,\\
\hat{b}_2&= \dfrac{c_{11}^2+4c_{02}^2+2c_{10}c_{12}-4c_{01}c_{21}-4c_{00}c_{22}}{16 |c'|^2}\,,\label{b-hat-i}\\
\hat{b}_3&=-\dfrac{-c_{11}c_{12}+2c_{22}c_{01}+2c_{02}c_{21}}{8 |c'|^2}\,,\\
\hat{b}_4&= -\dfrac{4c_{02}c_{22}-c_{12}^2}{16 |c'|^2}\,,
\end{align}
\end{subequations}
and also
\begin{equation}
\label{c-ij}
c_{20}=-c_{02}\,.
\end{equation}
Notice that this is a \emph{generalization} of Eqs.~(58) and (59) of~\cite{Ovcharenko:2025cpm}, respectively, because the gauge fixings  ${c_{00}=1}$, ${c_{11}=-2}$ have not been applied.

Now, performing a simple transformation
\begin{equation}
\label{transform-to-OP}
q = K\,r\,, \qquad
p = Ka\cos\theta\,, \qquad
\eta = K\,(t-a\,\phi)\,, \qquad
\sigma = -\frac{1}{Ka}\,\phi\,,
\end{equation}
the metric~\eqref{OPmetric} takes the form~\eqref{metric}, with the identification
\begin{equation}
\label{identificatyio-OP}
K = \sqrt{C_s}\,, \qquad
\Delta_r=Q\,, \qquad
\Delta_\theta= \frac{P}{a^2\sin^2\theta}\,.
\end{equation}
By comparing~\eqref{omega_exp_1} with~\eqref{Omega} we see that the constants $c_{ij}$ have to be related to $m,~a,~B,~e,~\alpha$ in the following way
\begin{align}
c_{00}&= 1+B^2(a^2+e^2)\,,\qquad
c_{01} = -2m\,\frac{B^2}{K}\,,\qquad
c_{02} = \frac{B^2}{K^2}\,,
\nonumber\\
c_{10}&= 2\,\frac{eB}{aK}\,,\qquad
c_{11} = -2\,\frac{\alpha}{aK^2}\,,\qquad
c_{12} = 0\,,
\label{c-ij-of-KNBR}\\
c_{20}&= -\frac{B^2}{K^2}\,,\qquad
c_{21} = 2(mB-\alpha e)\,\frac{B}{a^2K^3}\,,\qquad
c_{22} = (\alpha^2-B^2)\frac{1}{a^2K^4}\,.
\nonumber
\end{align}
Substituting them into the general expressions~\eqref{a-hat-i} and~\eqref{b-hat-i}, using also the relation 
\begin{equation}
4|c'|^2 = \frac{B^2}{a^2K^2}\,,\label{c'}
\end{equation}
we obtain
\begin{align}
\hat{a}_0&= a^2\,[1-B^2(m^2-a^2-e^2)]\,, \nonumber\\
\hat{a}_1&= -2(\alpha\,m-eB)\frac{a}{K}\,, \nonumber\\
\hat{a}_2&= -[1-B^2(m^2-a^2-e^2)-(mB-\alpha e)^2-a^2(\alpha^2-B^2)]\frac{1}{K^2}\,,\label{a-hat-KNBR}\\
\hat{a}_3&= 2(\alpha\,m-eB)\frac{1}{aK^3}\,, \nonumber\\
\hat{a}_4&=-[(mB-\alpha e)^2+a^2(\alpha^2-B^2)]\frac{1}{a^2K^4}\,, \nonumber
\end{align}
and
\begin{align}
\hat{b}_0&= (1+a^2B^2)(a^2+e^2)\,, \nonumber\\
\hat{b}_1&= -2\,[B(mB-\alpha e)(a^2+e^2)+m(1+a^2B^2)]\frac{1}{K}\,, \nonumber\\
\hat{b}_2&= [1+a^2B^2+4mB(m B-\alpha e)-(\alpha^2-B^2)(a^2+e^2)]\frac{1}{K^2}\,,\label{b-KNBR}\\
\hat{b}_3&=2[m(\alpha^2-B^2)-B(mB-\alpha e)]\frac{1}{K^3}\,, \nonumber\\
\hat{b}_4&= -(\alpha^2-B^2)\frac{1}{K^4}\,. \nonumber
\end{align}
With such explicit coefficients, the quartics~\eqref{p_exp_1} and~\eqref{q_exp_1}  give (using the simple relations~\eqref{transform-to-OP},~\eqref{identificatyio-OP}) exactly the factorized metric functions $\Delta_r$ and $\Delta_\theta$ given by~\eqref{delta-r-general-case} and~\eqref{delta-theta-general-case}, respectively.
Moreover, with the identification
\begin{equation}
c'=\frac{B}{2aK}\,e^{i(\gamma-\pi/2)}\,,
\end{equation}
the electromagnetic potential~\eqref{A-potential} takes the form~\eqref{OPpotential}, up to a constant gauge transformation.
This explicitly confirms the validity of the Einstein--Maxwell field equations~\eqref{EOM}.

\section{Twisting Subcases \texorpdfstring{$a\neq0$}{a!=0}}
\label{sec:twisting-subcases}
Let us discuss various particular subcases of the general spacetime \eqref{solution}--\eqref{functions-general-case}.
\subsection{Accelerating Kerr--Newman: no Bertotti--Robinson field, \texorpdfstring{$B \to 0$}{B -> 0}}

By setting $B \to 0$ we immediately obtain the accelerating Kerr--Newman solution
\begin{subequations}
\label{acc-kn}
\begin{align}
\Delta_r &= (r^2-2mr+a^2+e^2)(1-\alpha^2r^2) \,, \\
\Delta_\theta &= 1-2\alpha\,m\cos\theta+\alpha^2 (a^2+e^2)\cos^2\theta\,, \\
\Omega &= 1-\alpha r\cos\theta \,,\\
C_s & =1-\alpha^2 r_{+}^2 \,,\\
A_{\mu}dx^{\mu} & = -\frac{e}{\rho^2}\Bigl[\,r\cos\gamma\,(dt-a\sin^2\theta\, d\phi) +\cos\theta\,\sin\gamma\,(a\, dt-(r^2+a^2)\, d\phi)\Bigr] \,.
\end{align}
\end{subequations}
The resulting metric has the same form of the one appearing in Eq.~(14.43) of~\cite{Griffiths:2009dfa}, while the Maxwell field is slightly generalized because of the possibility of a a duality rotation between the electric and the magnetic charge.

\subsection{Non-regular Kerr--Newman--BR: no acceleration, \texorpdfstring{$\alpha=0$}{alpha=0}}

The choice $\alpha=0$ gives a Kerr--Newman black hole immersed in a Bertotti--Robinson background.
The spacetime has non-removable conical singularities, as can be argued form the expressions~\eqref{conical-difference}:
$\alpha=0$ implies that such an equation cannot be satisfied, and then cosmic strings are unavoidable.
The resulting spacetime in this case is described by the functions
\begin{subequations}
\begin{align}
\Delta_r &= (r^2-2mr+a^2+e^2)\bigl[1+B^2(r^2-2mr+a^2)\bigr] \,, \\
\Delta_\theta &= 1-B^2(m^2-a^2-e^2)+2e B\cos\theta+B^2(m^2-a^2)\cos^2\theta\,, \\
\Omega^2 &= \bigl(1+e B\cos\theta\bigr)^2 + B^2(r^2-2mr+a^2+e^2)\sin^2\theta \,,
\end{align}
\end{subequations}
and formally the same expression for the Maxwell field.

\subsection{Regular Kerr--Newman--BR: balance \texorpdfstring{$\alpha\,m=eB$}{alpha m=eB}}

We choose the acceleration parameter as $\alpha=\frac{eB}{m}$ to satisfy the regularity condition~\eqref{conical-difference}, and thus the spacetime functions become
\begin{subequations}
\begin{align}
\label{Delta_r_reguar}
\Delta_r &= (r^2-2mr+a^2+e^2)\Bigl[1+B^2(r^2-2mr+a^2+e^2)-\frac{e^2B^2}{m^2}(r - m )^2\Bigr] \,, \\
\Delta_\theta &= 1-B^2(m^2-a^2-e^2)+\frac{B^2}{m^2}(m^2-e^2)(m^2-a^2-e^2)\cos^2\theta\,, \\
\Omega^2 &= \Bigl[1-\frac{e B}{m}(r - m)\cos\theta\Bigr]^2 + B^2(r^2-2mr+a^2+e^2)\sin^2\theta\,,\\
\label{Cs-balanced}
C_s & = 1 - \frac{e^2B^2}{m^2} (m^2-a^2-e^2)\,.
\end{align}
\end{subequations}
After imposing the force-balanced condition $\alpha=\frac{eB}{m}$, it is no longer possible to take the $m=0$ subcase directly, since the various functions contain terms proportional to positive powers of $1/m$.
This is expected, because after
imposing the force-balanced condition the zero-mass limit $m\to0$ corresponds to an infinite acceleration, $\alpha=\frac{eB}{m}\to\infty$.
However, it is still
possible to take the limit $m\to0$ together with $B\to0$ such that $B/m$ remains finite.
Denoting $\alpha'=\lim_{m,B\to0}\frac{eB}{m}$, the resulting spacetime is the naked singularity arising from the massless accelerating Kerr--Newman black hole, i.e.~the $m=0$ subcase of~\eqref{acc-kn}, upon identifying
the acceleration parameter as $\alpha=\alpha'$.
On the other hand, the remaining parameters can be set to zero independently of the order of the limits, and this always results in well-defined subcases.

\subsubsection{Near-horizon near-extremal limit of the regular spacetime}
\label{sec:nhne}
We now study the geometry of the spacetime near the event horizon of the regular subcase, taken close to extremality. To this end, we define the constant $r_*=\sqrt{a^2+e^2}$ and introduce two new parameters, $\lambda$ and $\mu$, through $m^2=r_*^2+\lambda^2\mu$.
Then, after a change of coordinates and a gauge transformation as
\begin{subequations}
\begin{align}
&r=r_* + \lambda\,\varrho \,, \qquad
t = \frac{r_*^2+a^2}{\lambda}\tau \,, \qquad
\phi = \varphi + \frac{a}{\lambda}\tau \,, \qquad
A_\mu\,dx^{\mu}\mapsto A_\mu\,dx^{\mu}+\frac{e \,r_*\cos\gamma}{\lambda}d\tau \,,
\end{align}
\end{subequations}
we have that the near-horizon and near-extremal limit amounts to $\lambda\to0$ while keeping $\mu$ finite, which yields
\begin{subequations}
\begin{align}
{ds}^2 & =\Gamma(\theta)\biggl[-(\varrho^2-\mu){d\tau}^2 + \frac{{d\varrho}^2}{(\varrho^2-\mu)} +\alpha(\theta)d\theta^2\biggr]+\gamma(\theta)(d\varphi+k\, \varrho\, d\tau)^2\,,\\
A_{\mu}dx^{\mu} & = \frac{e^3\cos\gamma}{(r_{*}^2+a^2)} \varrho \,d\tau + \frac{e\bigl[a\, r_{*}\sin^2\theta\cos\gamma+(r_{*}^2+a^2)\cos\theta\sin\gamma\bigr]}{\Gamma(\theta)}(d\varphi+k\,\varrho\, d\tau)\,,
\end{align}
\end{subequations}
where
\begin{equation}
\Gamma(\theta)=r_{*}^2+a^2\cos^2\theta\,,\qquad \gamma(\theta) = \frac{(r_{*}^2+a^2)^2\sin^2\theta}{\Gamma(\theta)}\,,\qquad \alpha(\theta)=1\,,\qquad k=\frac{2 a r_{*}}{(r_{*}^2+a^2)}\,.
\end{equation}
We see that the resulting near-horizon, near-extremal limit is the same as that of the usual Kerr--Newman black hole, with the spacetime geometry corresponding to a warped and twisted product of $\mathrm{AdS}_2\times\mathbb{S}^2$. In this way we recover the so-called Meissner effect~\cite{Astorino:2015naa}, namely the expulsion of the external electromagnetic field, here the Bertotti--Robinson one, from the horizon of an extremal black hole. Notably, we find that, for this regular spacetime, exact extremality is not required, since the expulsion also occurs in the near-extremal regime.

\subsection{Regular extremal Kerr--Newman--BR: balance \texorpdfstring{$\alpha\,m=eB$}{m alpha=eB} and \texorpdfstring{$e^2=m^2-a^2$}{e2=m2-a2}}

Once again, we choose $\alpha=\frac{eB}{m}$ to satisfy the regularity condition~\eqref{conical-difference}, but now we also impose $e^2=m^2-a^2$ to reach extremality.
The functions are then
\begin{subequations}
\begin{align}
\Delta_r &= (r-m)^2\Bigl[1+\frac{a^2B^2}{m^2}(r-m)^2\Bigr] \,, \\
\Delta_\theta & = C_s = 1\,, \\
\Omega^2 &= \biggl[1-\frac{B\sqrt{m^2-a^2}}{m}(r - m)\cos\theta\biggr]^2 + B^2(r-m)^2\sin^2\theta \,.
\end{align}
\end{subequations}
The solutions is obviously regular, because of the choice of $\alpha$.

\subsection{Israel--Wilson--Perjes: balance \texorpdfstring{$\alpha\,m=eB$}{alpha m=eB} and \texorpdfstring{$e^2=m^2$}{e2=m2}}
Removing the conical singularities by setting $\alpha=\frac{eB}{m}$ and imposing $e^2=m^2$ (hence $\alpha^2=B^2$), we find that the spacetime~\eqref{solution} reduces to
\begin{subequations}
\begin{align}
\Delta_r &= \bigl[(r-m)^2+a^2\bigr]\bigl(1 + a^2B^2\bigr) \,, \\
\Delta_\theta & = C_s = 1 + a^2B^2\,, \\
\Omega^2 &= \bigl[1-B(r - m)\cos\theta\bigr]^2 + B^2\bigl[(r-m)^2+a^2\bigr]\sin^2\theta \,.
\end{align}
\end{subequations}
This solution belongs to the Israel--Wilson--Perjes class of metrics~\cite{Israel:1972vx,Perjes:1971gv}.
This can be easily verified by defining
\begin{subequations}
\begin{align}
\varrho & =\frac{(1+a^2B^2)\sqrt{(r-m)^2+a^2}\,\sin\theta}{\Omega^2}\,,\\
z &=\frac{\bigl[(r-m)+a^2B\cos\theta\bigr]\bigl[\cos\theta-B(r-m)\bigr]}{\Omega^2}
\end{align}
\end{subequations}
such that the metric becomes
\begin{equation}
{ds}^2 =-|V|^{-2}(dt-\omega\, d\phi)^2 + |V|^2({d\varrho}^2+{dz}^2+\varrho^2{d\phi}^2)\,,
\end{equation}
where
\begin{subequations}
\begin{align}
\omega & = -\frac{a m(2r-m)\sin^2\theta}{(r-m)^2+a^2\cos^2\theta} \,,\\
|V|^2& =\frac{\Omega^2}{(1+a^2B^2)}\biggl[\frac{(r^2+a^2\cos^2\theta)}{(r-m)^2+a^2\cos^2\theta}\biggr]\,,\\
V&=\frac{\sqrt{1+a^2B^2}}{B\sqrt{\varrho^2+(z+\frac{1}{B})^2}}+\frac{m(1+i a B)}{\sqrt{1+a^2B^2}\sqrt{\varrho^2+(z-i a)^2}} \,,
\end{align}
\end{subequations}
that satisfy the relation
\begin{equation}
\partial_\varrho\,\omega=2\varrho\,\mathrm{Im}\bigl(V^{*}\,\partial_z V\bigr)\,,\qquad
\partial_z\,\omega=-2\varrho\,\mathrm{Im}\bigl(V^{*}\,\partial_\varrho V\bigr)\,.
\end{equation}
For $a=0$ we have $\omega=0$ and the solution collapses to the Majumdar--Papapetrou~\eqref{MP} as found in~\cite{DiPinto:2026rvp, Ovcharenko:2026byw}, where indeed the transformation to cylindrical coordinates is the same.

\subsection{Accelerating Kerr--BR: no charge, \texorpdfstring{$e=0$}{e=0}}

Putting $e=0$ we obtain the accelerating (``genuine'') Kerr--BR black hole, that cannot be regularized since~\eqref{conical-difference} cannot be satisfied. Unless ${\alpha=0}$, which is the case studied in the next subsection. The metric functions are
\begin{subequations}
\begin{align}
\Delta_r &= (r^2-2mr+a^2)\bigl[1+B^2(r^2-2mr+a^2)-\alpha^2 r^2\bigr] \,, \\
\Delta_\theta &= 1-B^2(m^2-a^2)-2\alpha\,m\cos\theta+\bigl[m^2B^2+a^2(\alpha^2-B^2)\bigr]\cos^2\theta\,, \\
\Omega^2 &= \bigl(1-\alpha r\cos\theta\bigr)^2 + B^2(r^2-2mr+a^2)\sin^2\theta\,.
\end{align}
\end{subequations}
Extremality is reached when $m^2=a^2$, and it corresponds to
\begin{subequations}
\begin{align}
\Delta_r &= (r-a)^2\bigl[1+B^2(r-a)^2-\alpha^2 r^2\bigr] \,, \\
\Delta_\theta &= \bigl(1-\alpha a\cos\theta\bigr)^2\,, \\
\Omega^2 &= \bigl(1-\alpha r\cos\theta\bigr)^2 + B^2(r-a)^2\sin^2\theta \,.
\end{align}
\end{subequations}

\subsection{Kerr--BR: no charge and no acceleration, \texorpdfstring{$e=0=\alpha$}{e=0=alpha}}

The choice ${e=0=\alpha}$ guarantees that~\eqref{conical-difference} is satisfied, thus the solution is regular.
The functions are
\begin{subequations}
\begin{align}
\Delta_r &= (r^2-2mr+a^2)\bigl[1+B^2(r^2-2mr+a^2)\bigr] \,, \\
\Delta_\theta &= 1-B^2(m^2-a^2)\sin^2\theta\,, \\
\Omega^2 &= 1 + B^2(r^2-2mr+a^2)\sin^2\theta\,,\\
C_s &= 1\,.
\end{align}
\end{subequations}
This is, up to gauge transformations, the genuine Kerr--BR~\cite{Ovcharenko:2026tos}:
let the ``genuine'' quantities be denoted as $(\tilde{t},\tilde{r},\tilde{m},\tilde{a},\tilde{B}, \tilde{C}_s)$, then by rescaling the parameters and the coordinates as
\begin{subequations}
\begin{align}
m &= \frac{\tilde{m}}{\sqrt{1+\tilde{B}^2\tilde{m}^2}} \,, \qquad a = \tilde{a} \sqrt{1+\tilde{B}^2\tilde{m}^2}\,, \qquad B = \frac{\tilde{B}}{\sqrt{1-\tilde{a}^2\tilde{B}^2(1+\tilde{B}^2\tilde{m}^2)}} \,,\\
r &= \tilde{r}\,\sqrt{1+\tilde{B}^2\tilde{m}^2}\,,\qquad t= \tilde{t}\,\sqrt{1+\tilde{B}^2\tilde{m}^2}\,.
\end{align}
\end{subequations}
we check that the solution of~\cite{Ovcharenko:2026tos} reduces to the one above with $\tilde{C}_s=(1+\tilde{B}^2\tilde{m}^2)\bigl[1-\tilde{a}^2\tilde{B}^2(1+\tilde{B}^2\tilde{m}^2)\bigr]$, which is indeed the value of the constant $\tilde{C}_s$ needed to remove the conical singularities in that parametrization.

\subsection{Extremal Kerr--BR: no charge, no acceleration, \texorpdfstring{$e=0=\alpha$}{e=0=alpha}, and \texorpdfstring{$m^2=a^2$}{m2=a2}}

Again, the solution is regular since~\eqref{conical-difference} is satisfied, and the extremality condition $m^2=a^2$ boils down the functions to
\begin{subequations}
\begin{align}
\Delta_r &= (r-a)^2\bigl[1+B^2(r-a)^2\bigr] \,, \\
\Delta_\theta &= C_s=1\,, \\
\Omega^2 &= 1 + B^2(r-a)^2\sin^2\theta\,.
\end{align}
\end{subequations}

\section{Non-twisting subcase \texorpdfstring{$a=0$}{a=0}: Accelerating Reissner--Nordstr\"{o}m--BR}
\label{sec:non-twisting-subcases}
In general, by putting $a=0$ we obtain the non-twisting subcase of~\eqref{solution}, for which the metric and the potential simply to
\begin{subequations}
\label{static-rn}
\begin{align}
{ds}^2 & = \frac{1}{\Omega^2}
\biggl[-\frac{\Delta_r} {r^2}{dt}^2 + C^2_s\, r^2\biggl(\frac{{dr}^2}{\Delta_r}
+ \frac{{d\theta}^2}{\Delta_\theta}\biggr) + r^2\sin^2\theta\,\Delta_\theta \,{d\phi}^2\biggr] \,, \label{accelerating-rn-br-metric} \\
A_{\mu}dx^{\mu} & = \frac{\cos\gamma}{B}\biggl[ \frac{\Omega_{,\theta}}{r\sin\theta}-\alpha\biggr] dt
+ \frac{\sin\gamma}{B} \bigl(\Omega -1- r\,\Omega_{,r}\bigr) d\phi\,, \label{static-rn-potential}
\end{align}
\end{subequations}
with
\begin{subequations}
\label{static-rn-functions}
\begin{align}
\Delta_r &= (r^2-2mr+e^2)\bigl[1+B^2(r^2-2mr+e^2)-(\alpha r - e B)^2\bigr] \,, \\
\Delta_\theta &= 1-B^2(m^2-e^2)-2(\alpha\,m-e B)\cos\theta+(mB-\alpha e)^2\cos^2\theta\,, \\
\Omega^2 &= \bigl[1-(\alpha r - eB)\cos\theta\bigr]^2 + B^2(r^2-2mr+e^2)\sin^2\theta\,,\\
C_s&=1-(\alpha r_+-e B)^2\,,
\end{align}
\end{subequations}
where now $r_{\pm}=m\pm\sqrt{m^2-e^2}$.

We can analyze this class of non-twisting solutions by specializing to further subcases.

\subsection{Regular Reissner--Nordstr\"{o}m--BR: balance \texorpdfstring{$\alpha\,m=eB$}{ alpha m=eB}}

In order to satisfy the regularity condition~\eqref{conical-difference} we choose $\alpha=\frac{eB}{m}$, and find
\begin{subequations}
\begin{align}
\Delta_r &= (r^2-2mr+e^2)\biggl[1+B^2(r^2-2mr+e^2)-\frac{e^2 B^2}{m^2}(r-m)^2\biggr] \,, \\
\Delta_\theta &= 1-B^2(m^2-e^2)+\frac{B^2}{m^2}(m^2-e^2)^2\cos^2\theta\,, \\
\Omega^2 &= \biggl[1-\frac{e B}{m}(r - m)\cos\theta\biggr]^2 + B^2(r^2-2mr+e^2)\sin^2\theta\,. \\
C_s & = 1 - \frac{e^2B^2}{m^2} (m^2 - e^2) \,.
\end{align}
\end{subequations}
Extremality requires $e^2=m^2$, which in turn implies $\alpha^2=B^2$ and results in a spacetime belonging to the Majumdar--Papapetrou class~\cite{Majumdar:1947eu, Papaetrou:1947ib}, as found in~\cite{DiPinto:2026rvp, Ovcharenko:2026byw}, corresponding to
\begin{subequations}
\label{MP}
\begin{align}
\Delta_r &= (r-m)^2\,, \\
\Delta_\theta &= C_s=1\,, \\
\Omega^2 &= \bigl[1-B(r - m)\cos\theta\bigr]^2 + B^2(r-m)^2\sin^2\theta\,.
\end{align}
\end{subequations}

\subsection{Accelerating Schwarzschild--BR: no charge, \texorpdfstring{$e=0$}{e=0}}
By putting $e=0$ the balance condition~\eqref{conical-difference} cannot be satisfied, thus the resulting spacetime is not regular and it is given by
\begin{subequations}
\begin{align}
\Delta_r &= (r^2-2mr)\bigl[1+B^2(r^2-2mr)-\alpha^2 r^2\bigr] \,, \\
\Delta_\theta &= 1-B^2m^2-2\alpha\,m\cos\theta+B^2m^2\cos^2\theta\,, \\
\Omega^2 &= \bigl(1-\alpha r\cos\theta\bigr)^2 + B^2(r^2-2mr)\sin^2\theta\,,\\
C_s&=1-4\alpha^2 m^2\,.
\end{align}
\end{subequations}
The relation with the accelerating Schwarzschild black hole presented
in~\cite{Ovcharenko:2026byw} is made explicit implementing the transformations (the tilde quantities are for the quantities of~\cite{Ovcharenko:2026byw})
\begin{subequations}
\label{transformations-c-metric-br}
\begin{align}
m &= \frac{\tilde{m}}{\sqrt{1+\tilde{B}^2\tilde{m}^2}} \,, \qquad B = \tilde{B} \,,\qquad \alpha = \frac{\tilde{\alpha}}{\sqrt{1+\tilde{B}^2\tilde{m}^2}}\,,\\
r &= \frac{\tilde{r}\,\sqrt{1+\tilde{B}^2\tilde{m}^2}}{1+\tilde{B}^2\tilde{m}\,\tilde{r}}\,,\qquad t= \tilde{t}\,\sqrt{1+\tilde{B}^2\tilde{m}^2}\,,
\end{align}
\end{subequations}
up to the identification of $\tilde{C}_s=1+\tilde{B}^2\tilde{m}^2-\frac{4 \tilde{\alpha}^2 \tilde{m}^2}{1+\tilde{B}^2 \tilde{m}^{2}}$ for the resulting spacetime.

\subsection{Schwarzschild--BR: no charge and no acceleration, \texorpdfstring{$e=0=\alpha$}{e=0=alpha}}

Finally, by choosing ${e=0=\alpha}$ the solution is regular, and it boils down to
\begin{subequations}
\begin{align}
\Delta_r &= (r^2-2mr)\bigl[1+B^2(r^2-2mr)\bigr] \,, \\
\Delta_\theta &= 1-B^2m^2\sin^2\theta\,, \\
\Omega^2 &= 1 + B^2(r^2-2mr)\sin^2\theta\,,\\
C_s&=1\,,
\end{align}
\end{subequations}
which, by means of the transformations~\eqref{transformations-c-metric-br} with $\alpha=\tilde{\alpha}=0$, is directly related to the Schwarzschild--BR solution first presented in~\cite{Podolsky:2025tle}.

\subsection{Relation of the non-twisting subfamily to the Alekseev--Astorino RN--BR}
\label{subsec:alekseev}
We now show that, for a certain range of the parameters, specified below in equation~\eqref{cyl-range}, the non-twisting subfamily~\eqref{static-rn}, when written in cylindrical Weyl coordinates $(\tau,\varrho,z,\varphi)$ coincides exactly with the solution found in~\cite{Astorino:2026nhd}, which is the dyonic
generalization of Alekseev's accelerating Reissner--Nordstr\"{o}m black hole in a
Bertotti--Robinson background~\cite{Alekseev:2025czq} and is given by
\begin{subequations}
\label{cyl-weyl}
\begin{align}
ds^2& =g_{\tau \tau}\,{d\tau}^2+C_{f}\,g_{\varrho\varrho}\,({d\varrho}^2+{dz}^2)-\frac{\varrho^2}{g_{\tau \tau}}\,{d\varphi}^2 \,,\label{cyl-weyl-metric}\\
A_{\mu}dx^{\mu} & = \cos\gamma\, A_{\tau}\,d{\tau}+\sin\gamma \,A_{\varphi}\,d{\varphi} \,,\label{cyl-weyl-potential}
\end{align}
\end{subequations}
where
\begin{subequations}
\label{cyl-weyl-functions}
\begin{align}
A_{\tau}&=-\frac{(x_2^2-\sigma^2) (x_1 + \mu y_2)+\nu (x_1^2 + b^2) (x_2 + \mu y_1)}{b\, \bigl[x_2^2-\sigma^2 - \nu^2 (x_1^2 + b^2)\bigr]} \,,\\
A_\varphi &= -b \,  \frac{\mu\,(1-\nu^2)+(x_2+\nu x_1)\,(y_1-\nu y_2)}
{(x_2+\nu x_1)+\mu\,(y_1+\nu y_2)} \,,\\
g_{\tau \tau}&=-\frac{(x_1^2+b^2)(x_2^2-\sigma^2)\,\bigl[x_2+\mu y_1+\nu (x_1+\mu y_2)\bigr]^2}{b^{2}\,\bigl[x_2^2-\sigma^2-\nu ^2(x_1^2 + b^2)\bigr]^2}\,,\\
g_{\varrho \varrho}& =\frac{f_{0}\,b^{2}D^2}{(x_1^2+b^2y_1^2)(x_2^2-\sigma^2y_2^2)}\,,\\[2mm]
\begin{split}
D&=\bigl[\ell^2+(b^2+\mu^2)(1-\nu ^2)\bigr]\bigl[x_2+\mu y_1+\nu (x_1+\mu y_2)\bigr]\\
&\quad-2\bigl[\ell\nu +\mu(1-\nu ^2)\bigr]\bigl[\ell(x_1-\mu y_2)+(b^2+\mu^2)(y_1+\nu  y_2)\bigr]\,,
\end{split}
\end{align}
\end{subequations}
with the constants
\begin{subequations}
\label{cyl-weyl-constants}
\begin{align}
f_{0}&=\frac{1}{\Bigl[\bigl(\ell+(1-\nu)\mu\bigr)^2+(1-\nu)^2b^2\Bigr]^2}\,,\\
\sigma&=\sqrt{\mu^2+2\ell\mu\nu -(b^2+\mu^2)\nu ^2}\,,\qquad \ell=z_2-z_1\,.
\end{align}
\end{subequations}
In this form, the parameter $b$ describes the Bertotti--Robinson electromagnetic field, $\mu$ and $\nu$ are related to the mass and the charge of the black hole, respectively, $z_1$ is a constant that can be set to any value by a translation along the symmetry axis, $\ell=z_2-z_1$ is the position of the black hole on the same axis, while $C_f$, as briefly mentioned in section~\ref{sec:general}, is the gauge constant of the metric analogous to $C_s^2$.
The functions $x_2$ and $y_2$ are the prolate spheroidal coordinates centered on the black hole
\begin{equation}
\label{cyl-x2-y2}
x_2=\frac{1}{2}(R_{+}+R_{-})\,,\qquad y_2=\frac{R_{+}-R_{-}}{2\sigma}\,,\qquad
R_\pm =\sqrt{\varrho^2+(z-z_2\pm\sigma)^2}\,,
\end{equation}
while the functions $x_1$ and $y_1$ are the coordinates adapted to the Bertotti--Robinson
background, which are defined implicitly by $\varrho^2=(x_1^2+b^2)(1-y_1^2)$ and
$z-z_1=x_1y_1$, and whose explicit expressions are
\begin{align}
\label{cyl-x1-y1}
\begin{split}
x_1 &= \frac{z - z_1}{y_{1}} \,, \\
y_{1}&=-\frac{\sqrt{b^2-\varrho^2-(z-z_1)^2+\sqrt{\bigl[b^2+\varrho^2+(z-z_1)^2\bigr]^2-4b^2\varrho^2}}}{\sqrt{2}\,b} \,.
\end{split}
\end{align}
The explicit transformation that maps the accelerating Reissner--Nordstr\"{o}m black hole in Bertotti--Robinson from our parametrization~\eqref{static-rn} in spherical
coordinates $(t,r,\theta,\phi)$, to the form given above in Weyl coordinates
$(\tau,\varrho,z,\varphi)$, is
\begin{align}
\label{cyl-map}
\begin{split}
\varrho & = \frac{\sqrt{\Delta_r \Delta_\theta}}{\Omega^2}\,\sin\theta \,,\\
z - z_2 & = \frac{(\alpha r- e B- \cos\theta)\bigl[(\alpha\,m - e B)\,r\cos\theta+e\,(m B- \alpha e)\cos\theta-(r-m)\bigr]}{\Omega^2}\,, \\
\tau &=\frac{\sqrt{(B^2-\alpha^2)-B^2(m B-\alpha e)^2}}{B}\, t\,, \qquad \varphi = \frac{B}{\sqrt{(B^2-\alpha^2)-B^2(m B-\alpha e)^2}}\,\phi\,,
\end{split}
\end{align}
where $\Delta_r$, $\Delta_\theta$ and $\Omega$ are the functions defined in~\eqref{static-rn-functions}.
Regarding the parameters, the identification is as follows
\begin{subequations}
\label{cyl-map-parameters}
\begin{align}
\nu  &= e B \,, \qquad \mu = m-\frac{e\alpha}{B} \,, \qquad
\ell  =z_2-z_1= \frac{\alpha}{B^2}\,,
\qquad \Rightarrow \qquad \sigma = \sqrt{m^2-e^2} \,,\\
b&=\frac{\sqrt{(B^2-\alpha^2)-B^2(m B-\alpha e)^2}}{B^2}\,,\\
C_f &= \frac{C^2_s\,B^2}{\bigl[1-B^2(m^2-e^2)-2(\alpha\,m - e B) + (m B-\alpha e)^2\bigr]^2\bigl[(B^2-\alpha^2)-B^2(m B-\alpha e)^2\bigr]} \,.
\end{align}
\end{subequations}
As we can see, the $\nu$ parameter is exactly the black hole charge $e$ times the value of the Bertotti--Robinson field $B$, $\mu$ is the black hole mass $m$ plus a correction due to the charge, while the position $\ell$ of the black hole on the symmetry axis is proportional to the acceleration $\alpha$.

To be precise, in order to fully map the two forms into each other, it is also necessary to perform the following constant gauge transformation of the electromagnetic potential:
\begin{equation}
\label{cyl-gauge}
A^{\mathrm{(sph)}}_{\mu}dx^{\mu}\mapsto A^{\mathrm{(sph)}}_{\mu}dx^{\mu} +\frac{\alpha\cos\gamma}{B}\,dt+\frac{\sin\gamma}{B}\,d\phi\,.
\end{equation}

We stress that this identification between the solution in spherical coordinates and the one
in Weyl coordinates is well defined only when the above transformations and relations are
real, i.e.~for
\begin{equation}
\label{cyl-range}
B^2-\alpha^2 > B^2(m B-\alpha e)^2 \,,
\end{equation}
which, in particular, requires $\alpha^2<B^2$, in agreement with the known relations between
the uncharged ($e=0$) subcases~\cite{Hong:2026hep}. In this sense, our non-twisting
subfamily~\eqref{static-rn} is more general than the ones found
in~\cite{Alekseev:2025czq,Astorino:2026nhd}, since it is not restricted to the above range~\eqref{cyl-range} of the parameters.

\subsection{Relation of the non-twisting subfamily to the Van den Bergh--Carminati solutions}
\label{subsec:VdB-C}
Here we present the explicit relation between the accelerating Reissner--Nordstr\"{o}m--BR solution~\eqref{static-rn} and the Van den Bergh--Carminati~\cite{VandenBergh:2020lvf}, which represents the most general class of Robinson--Trautman (i.e.~shear-free, non-twisting, and expanding) solutions of Petrov type~$D$ with a non-aligned electromagnetic field.
The relation between the two metrics follows a procedure similar to that used in~\cite{Ovcharenko:2026byw}, so we do not enter into very specific details and only provide the explicit relations.
However, an important point is that the Van den Bergh--Carminati class encompasses three distinct subcases, corresponding to different values of the quantities $h$ and $j$ built from the optical scalars, the Maxwell scalars, and the Weyl scalars, namely $hj\neq0$, $h=0$, and $j=0$.
The main physical distinction is that, in the subcase $hj\neq0$, the aligned component of the electromagnetic field, $\Phi_1$, is independent of the non-aligned one, $\Phi_2$, while in the subcases $h=0$ and $j=0$ they are \emph{not} independent.
For all three subcases, the metric in the Van den Bergh--Carminati coordinates $(\eta,u,p,\sigma)$ takes the following form
\begin{equation}
ds^2=\frac{K^2}{2N}\Bigl(-{\xi}^2{d\eta}^2+\xi^{-2}{du}^2+\varsigma^{-2}{dp}^2+{\varsigma}^2d\sigma^2\Bigr)\,, \label{vnb-c-form}
\end{equation}
where $\xi^2(u)$ is a polynomial in $u$ of degree up to four, $\varsigma^2(p)$ is a polynomial in $p$ of degree up to four, $N(p, u)$ is quadratic in both $p$ and $u$, while $K^2$ is a constant.
The specific degrees of the polynomials are determined by which of the three subcases, i.e., which values of $h$ and $j$, is considered.
Quite interestingly, in what follows we also show that the ansatz for the $j=0$ subcase provided by Van den Bergh and Carminati is actually incomplete, since it does not encompass the non-twisting regular extremal subcase $\alpha=B$, $m=e$, i.e.~the Majumdar--Papapetrou solution~\eqref{MP}. For this reason we also provide a general form for $j=0$ such that it also encompasses the regular extremal subcase as well.

We start by setting $y=1/r$, $x=\cos\theta$ in the non-twisting metric~\eqref{accelerating-rn-br-metric}, which yields
\begin{equation}
{ds}^2=\frac{1}{\pazocal{W}}\Bigl(-\pazocal{F}\,{dt}^2+\frac{{dy}^2}{\pazocal{F}}+\frac{{dx}^2}{\pazocal{P}}+\pazocal{P}\,{d\phi}^2\Bigr)\,,
\end{equation}
where
\begin{subequations}
\begin{align}
\begin{split}
\pazocal{P}(x)&=(1-x^2)\,\Delta_{\theta}(x)\\
& = (1-x^2)\bigl[1-B^2(m^2-e^2)-2(\alpha\,m-eB)\,x+(mB-\alpha e)^2x^2\bigr]\,,
\end{split} \label{Px}\\
\begin{split}
\pazocal{F}(y)&=y^4\,\Delta_{r}(1/y)\\
&=(1-2my+e^2y^2)\bigl[y^2+B^2(1-2my+e^2y^2)-(\alpha  - e By)^2\bigr]\,,
\end{split} \label{Fy}\\
\begin{split}
\pazocal{W}(y,x)&=y^2\Omega^2(y,x)\\
&= \bigl[y-(\alpha- eBy)x\bigr]^2 + B^2(1-2my+e^2y^2)(1-x^2) \,.
\end{split}
\end{align}
\end{subequations}
Then, we can cast it in the Van den Bergh--Carminati form~\eqref{vnb-c-form} by making the following identifications:
\begin{align}
\begin{split}
\frac{1}{r}&=y=u_0+u_{1} u\,,\qquad \qquad t=\frac{\eta}{s}\,,\\
\cos\theta&=x=p_0+p_1 p\,, \qquad \qquad \phi=\frac{u_1}{s\, p_1}\sigma\,,
\end{split}
\end{align}
for which
\begin{align}
\begin{split}
\xi^2(u)&=\frac{\pazocal{F}(u_0+u_1 u)}{s\,u_1}\,,\qquad
\varsigma^2(p)=\frac{u_1\,\pazocal{P}(p_0+p_1 p)}{s\,p_1^2}\,,\\
N(u,p)&=\frac{s\, K^2}{2u_1}\,\pazocal{W}(u_0 + u_1 u,p_0+\,p_1p)\,.
\end{split}
\end{align}

\subsubsection{Uncharged subcase \texorpdfstring{$e=0$}{e=0}: \texorpdfstring{$h=0$}{h=0}}

For $e=0$, the function $\pazocal{F}(y)$ defined in~\eqref{Fy} is a \emph{cubic} polynomial in $y$.
Therefore, the metric should belong to the $h=0$ subcase, for which, in terms of the Van den Bergh--Carminati parameters $\Xi_0$, $\Sigma_0$, $Q_0$ and $P_0$, the metric functions are given by
\begin{subequations}
\begin{align}
N&=\Bigl(u-\frac{6\Sigma_0}{\Xi_0}\Bigr)p^2+\frac{3Q_0}{\Xi_0}\,p-\frac{1}{3}\Xi_0u^2-2\Sigma_0u+P_0-\frac{12\Sigma_0^2}{\Xi_0}\,,\\
\xi^2&=\frac{1}{3}\Xi_0u^3-P_0u+\frac{3}{4\Xi_0^2}\bigl(8\Xi_0\Sigma_0P_0-96\Sigma_0^3+3Q_0^2\bigr)\,,\\
\varsigma^2&=-\frac{1}{4}p^4+3\Sigma_0p^2-Q_0p-\frac{1}{3}\Xi_0P_0+3\Sigma_0^2 \,.
\end{align}
\end{subequations}
Indeed the two forms coincide provided that the parameters are identified as
\begin{subequations}
\begin{equation}
u_0=\frac{1 + 4 m^2B^2}{6\,m}\,,\qquad \,\,p_0=\frac{\alpha}{2m B^2}\,,\qquad
s=4m^2 B^2 p_1^2u_{1}\,,\qquad K^2=\frac{1}{4 m^3 B^4 p_1^4 u_{1}}\,,
\end{equation}
while $p_1$ and $u_1$ are pure gauge, in the sense that they can be set to any value.
Then, the Van den Bergh--Carminati parameters are given by
\begin{align}
\begin{split}
\Xi_0&=-\frac{3\,u_{1}}{2 m B^2p_1^2}\,, \qquad  \qquad \quad \,\, \Sigma_0=\frac{3 \alpha^2 -2B^2(1-2m^2B^2)}{24m^2B^4p_1^2}\,,\\
Q_0&=-\frac{\alpha(\alpha^2-B^2)}{4 m^3 B^6p_1^3}\,, \qquad \qquad P_0=-\frac{1-16m^2B^2(1-m^2B^2)+12m^2\alpha^2}{24 m^3 B^2p_1^2u_{1}}\,.
\end{split}
\end{align}
\end{subequations}

\subsubsection{Charged case \texorpdfstring{$e\neq0$}{e!=0} with \texorpdfstring{$mB-\alpha e\neq0$}{mB-alpha e!=0}: \texorpdfstring{$hj\neq0$}{hj!=0}}

In a similar way, for $e\neq0$ and $m B -\alpha e\neq 0$ we have that the non-twisting solution~\eqref{static-rn} corresponds to the $hj\neq0$ subcase
\begin{subequations}
\begin{align}
N&=u p^2-p\,u^2-\frac{P_0}{2}(u-p)^2+2\Xi_0(p-2u)+2\Sigma_0(u-2p)+Q_0\,,\\
\xi^2&=\frac{1}{4}u^4+3\Xi_0u^2-\bigl[P_0(\Sigma_0+\Xi_0)+Q_0\bigr]u+(2\Sigma_0-\Xi_0)^2+\frac{1}{2}P_0Q_0\,,\\
\varsigma^2&=-\frac{1}{4}p^4+3\Sigma_0p^2+\bigl[P_0(\Sigma_0+\Xi_0)-Q_0\bigr]p-(2\Xi_0-\Sigma_0)^2-\frac{1}{2}P_0Q_0 \,,
\end{align}
\end{subequations}
by identifying the constants as
\begin{subequations}
\begin{align}
\begin{split}
p_0&=\frac{(\alpha\,m-e B)}{2(m B - \alpha e)^2}\,, \,\,\,  \,\quad\quad\qquad \qquad
p_1=-\frac{e\,u_1}{(m B - \alpha e)}\,,\\
u_0&=\frac{1}{2e^2}\bigl[m+e^2B(m B - \alpha e)\bigr]\,,\qquad s=4 e^2 u_{1}^3\,,\qquad
K^2=\frac{(m B - \alpha e)}{4 e^4 B\, u_{1}^5}\,,
\end{split}
\end{align}
while $u_1$ is still pure gauge, and by identifying the parameters as
\begin{align}
\begin{split}
\Xi_0&=-\frac{N_\Xi}{24\,e^4u_{1}^2}\,,\qquad \qquad \qquad \quad
\Sigma_0=-\frac{N_\Sigma}{24\,e^2\,(m B - \alpha e)^2u_{1}^2}\,,\\
P_0&=-\frac{N_P}{e^2 B\,(m B - \alpha e)u_{1}}\,, \quad \qquad Q_0=P_0(\Sigma_0+\Xi_0)+\frac{(\alpha\,m - e B)N_Q}{4 e^3(m B -\alpha e)^3 u_1^3}\,,
\end{split}
\end{align}
where
\begin{align}
\begin{split}
N_\Xi&=3\bigl[m-e^2B(mB-\alpha e)\bigr]^2-2\,e^2\,\bigl[1-B^2(m^2-e^2)-(m B -\alpha e)^2\bigr]\,,\\
N_\Sigma&=2\,(m B -\alpha e)^2\bigl[1-B^2(m^2-e^2)-(m B -\alpha e)^2\bigr]-3\,(\alpha\,m-eB)^2\,,\\
N_P&=(1+e^2B^2)\,(m B -\alpha e)^2+eB\,(\alpha\,m-eB)\,,\\
N_Q&=(\alpha\,m-eB)^2-(m B -\alpha e)^2\bigl[1-B^2(m^2-e^2)\bigr]-(m B -\alpha e)^4\,.
\end{split}
\end{align}
\end{subequations}
As we can see, the quantity $m B -\alpha e$ appears in several denominators, hence the requirement that $mB-\alpha e\neq0$.

\subsubsection{Charged case \texorpdfstring{$e\neq0$}{e!=0} with \texorpdfstring{$mB-\alpha e=0$}{mB-alpha e=0}: \texorpdfstring{$j=0$}{j=0}}

Finally, the remaining subcase $e\neq0$ with $mB-\alpha e=0$ should therefore corresponds to the $j=0$ solution obtained by Van den Bergh and Carminati
\begin{subequations}
\label{j0}
\begin{align}
N&=\Bigl(\frac{6\Xi_0}{\Sigma_0}-p\Bigr)u^2-\frac{1}{3}\Sigma_0 p^2+3\frac{Q_0}{\Sigma_0}u-2\Xi_0p+P_0-\frac{12 \Xi_0^2}{\Sigma_0}\,,\\
\xi^2&=\frac{1}{4}u^4+3\Xi_0u^2+Q_0u+\frac{1}{3}P_0\Sigma_0-3\Xi_0^2\,,\\
\varsigma^2&=\frac{1}{3}\Sigma_0p^3-P_0p+\frac{3}{4\Sigma_0^2}(8\Xi_0\Sigma_0P_0-96\Xi_0^3-3Q_0^2) \,.
\end{align}
\end{subequations}
However, as briefly mentioned above, we prove here that the above ansatz for $j=0$ is actually not the most general one.
Indeed, setting $\alpha=\frac{m B}{e}$ and identifying the various constants and parameters yields the following result:
\begin{align}
\begin{split}
u_0&=\frac{m}{2 e^2}\,, \quad p_0=\frac{e\bigl[1-B^2(m^2-e^2)\bigr]}{6 B(m^2-e^2)}\,, \qquad
s =4 e^2 u_1^3\,,\qquad  K^2 = -\frac{1}{4 e^3B\, p_1 u_1^4}\,, \\
\Xi_0&=-\frac{m^2+2(m^2-e^2)(1+e^2B^2)}{24 e^4 u_1^2}\,,\quad\Sigma_0=\frac{3 B (m^2-e^2)p_1 }{2 e^3 u_1^2}\,,\\
Q_0&=-\frac{m(m^2-e^2)(1-e^2B^2)}{4e^6 u_1^3}\,,\quad P_0=\frac{e^2\bigl[1-B^2(m^2-e^2)\bigr]^2+12 B^2(m^2-e^2)^2}{24 e^3B (m^2-e^2)p_1u_1^2}\,.
\end{split}
\end{align}
This identification is manifestly singular for $m=e$, for which the requirement $mB-\alpha e=0$ reduces to $\alpha=B$, and therefore corresponds to the Majumdar--Papapetrou subcase~\eqref{MP}.

This remark leads to an apparently contradictory conclusion.
In the sense that, on the one hand, the Van den Bergh--Carminati represents the most general class of Robinson--Trautman solutions of algebraic type~$D$ with a non-aligned electromagnetic field.
On the other hand, it does not seem possible to identify directly, within this class, the extremal regular Reissner--Nordstr\"om--BR~\eqref{MP}.
The resolution is, however, that the Van den Bergh--Carminati functions as written in~\eqref{j0} do not represent the most general $j=0$ solution.
This is due to the fact that, in their original paper~\cite{VandenBergh:2020lvf}, the authors obtained the ansatz for $j=0$ by analogy with the $h=0$ one, since, as explained in that paper, there is a transformation relating them.
While it is true that $\Xi_0\neq0$ must hold for $h=0$, it is not mandatory that $\Sigma_0\neq0$ for $j=0$.

Retracing the original derivation of Van den Bergh and Carminati, we find that, for $j=0$, allowing for the possibility that $\Sigma_0$ can vanish, results in
\begin{subequations}
\begin{align}
N&=-\tilde{p}\,u^{2}-\frac{1}{3}\Sigma_0\,\tilde{p}^2+\tilde {Q}_0\,u-6\Xi_0\,\tilde{p}+\tilde{P}_0\,,\\
\xi^{2}&=\frac{1}{4}u^{4}+3\Xi_0 u^2+\frac{1}{3}\Sigma_0\tilde{Q}_0 u+\frac{1}{3}\tilde{P}_0\Sigma_0+9\Xi_0^2\,,\\
\varsigma^{2}&=\frac{1}{3}\Sigma_0\,\tilde{p}^3+6\Xi_0\,\tilde{p}^2-\tilde{P}_0\,\tilde{p}-\frac{1}{4}\tilde{Q}_0^{2}\,,
\end{align}
\end{subequations}
which is related to the previous form~\eqref{j0} by identifying
\begin{equation}
 \tilde Q_0=\frac{3Q_0}{\Sigma_0},\qquad \tilde P_0=P_0-\frac{36\,\Xi_0^{2}}{\Sigma_0}\,,\qquad \tilde{p}=p-\frac{6 \Xi_0}{\Sigma_0}\,.\label{mapping-j0}
\end{equation}
As we can see, this new form is well defined for $\Sigma_0=0$, whereas the mapping~\eqref{mapping-j0} between the two forms is not.
In this complete form, the identification with the subcase $e\neq0$, $mB-\alpha e=0$ of the non-twisting solution~\eqref{static-rn} is regular for all values of the parameters, and is given by
\begin{align}
\begin{split}
u_0&=\frac{m}{2 e^2}\,, \qquad p_0=-\frac{1+e^2B^2}{2 e B}\,, \qquad s=4 e^2 u_1^3\,,\qquad  K^2 = -\frac{1}{4 e^3B\, p_1 u_1^4}\,, \\
\Xi_0&=-\frac{m^2+2(m^2-e^2)(1+e^2B^2)}{24 e^4 u_1^2}\,,\quad\Sigma_0=\frac{3 B (m^2-e^2)p_1 }{2 e^3 u_1^2}\,,\\
\tilde{Q}_0&=-\frac{m(1-e^2B^2)}{2e^3B\,p_1 u_1}\,,\quad \tilde{P}_0=\frac{e^2(1-e^2B^2)^2-m^2(3+e^4B^4)}{8 e^5B \,p_1u_1^2}\,.
\end{split}
\end{align}

\section{Conserved charges and thermodynamics via the covariant phase space for the regular spacetime}
\label{sec:surface-charges}
The conserved charges for the Kerr--Newman black hole embedded in the external Bertotti--Robinson electromagnetic field can be computed with the covariant phase space methods~\cite{Iyer:1994ys,Barnich:2001jy,Barnich:2007bf,Compere:2009dp}, which is briefly summarized here.

Let $\Psi=(g_{\mu\nu},A_\mu)$ denote a solution and $\bar{\Psi}=(\bar{g}_{\mu\nu},\bar{A}_\mu)$ a reference solution, which can be Minkowski, as in the present case, when the physical parameters $m$, $a$, $e$, $B$ all vanish.
A path denoted by $\Psi_s=[g_{\mu\nu}(s),A_\mu(s)]$, where $0\leq s\leq1$, connects the reference and the generic solution.
Define the variation of the metric and of the electromagnetic field with respect to the free physical parameters of the solution\footnote{The free integration constant of the solution depends on the parameter $s$.
For instance $\delta g_{\mu\nu} = \partial_m g_{\mu\nu} \delta m +\partial_a g_{\mu\nu} \delta a +\partial_e g_{\mu\nu} \delta e + \partial_B g_{\mu\nu} \delta B$.}
\begin{equation}
h_{\mu\nu} \coloneqq \delta g_{\mu\nu}\,, \qquad
v_\mu \coloneqq \delta A_\mu  \,.
\end{equation}
Then the finite charges, with respect to the symmetry $(\xi,\lambda)$, are computed by evaluating
\begin{equation}
\pazocal{Q}_{(\xi,\lambda)}[\Psi,\bar{\Psi}] =
\frac{1}{16\pi} \int^\Psi_{\bar{\Psi}} \int_\pazocal{S} K_{(\xi,\lambda)}^{\mu\nu}(d^2x)_{\mu\nu} \,,
\end{equation}
where the charge density
\begin{equation}
K^{\mu\nu}_{(\xi,\lambda)} =
K_{\xi;\mathrm{grav}}^{\mu\nu}
+ 4K_{\lambda;\mathrm{elec}}^{\mu\nu} \,,
\end{equation}
is given by the gravitational and the electromagnetic contributions\footnote{Apparent differences with respect to~\cite{Compere:2009dp} come from the fact that here exact symmetries are used to compute the charges, for instance $\xi$ is a Killing vector, so the extra term vanishes.}, respectively
\begin{subequations}
\begin{align}
K_{\xi;\mathrm{grav}}^{\mu\nu} & = 2 \xi^\mu\nabla_\sigma h^{\nu\sigma} -2\xi^\mu\nabla^\nu h - 2\xi_\sigma\nabla^\mu h^{\nu\sigma} - h\nabla^\mu\xi^\nu + h^{\sigma\mu} \left(\nabla_\sigma\xi^\nu-\nabla^\nu\xi_\sigma\right) \,, \\
K_{\lambda;\mathrm{elec}}^{\mu\nu} & = \left( 2 h^{\mu \rho} F_\rho^{\ \nu} -\delta F^{\mu\nu} - \frac{1}{2} h F^{\mu \nu} \right) (A_\sigma \xi^\sigma + \lambda) - F^{\mu \nu} \delta A_\rho \xi^\rho - 2 \xi^\mu F^{\nu\rho} \delta A_\rho \,,
\end{align}
\end{subequations}
with
\begin{equation}
h = g^{\mu\nu}h_{\mu\nu} \,, \qquad
h^{\mu\nu} = g^{\mu\alpha}g^{\nu\beta}h_{\alpha\beta} \,, \qquad
\delta F_{\mu\nu} = \partial_\mu \delta A_\nu - \partial_\nu \delta A_\mu \,, \qquad
\delta F^{\mu\nu} = g^{\mu\rho} g^{\nu\sigma} \delta F_{\rho\sigma} \,.
\end{equation}
In four spacetime dimensions, the integration surface $\pazocal{S}$ is defined, for fixed radial and time coordinates, from the surface-element by
\begin{equation}
(d^2x)_{\mu\nu} = \frac{\sqrt{-g}}{4} \,\varepsilon_{\mu\nu\alpha\beta}\,
dx^\alpha\wedge dx^\beta \,.
\end{equation}
The conserved charges for the solution~\eqref{solution} with~\eqref{Delta_r_reguar} and~\eqref{Cs} can be obtained considering the associated symmetry generator.
The \emph{mass} $\mathrm{M}$ and \emph{angular momentum} $\mathrm{J}$ are given by considering $(\partial_t,0)$ and $(-\partial_\phi,0)$, respectively, while the \emph{electric charge} $\mathrm{Q}_e$ is computed from the gauge generator  $(0,\lambda =-1)$.
Therefore we have that
\begin{subequations}
\label{eq:charges}
\begin{align}
\mathrm{M} & := {\pazocal{Q}}_{(\partial_t,0)} = m \,, \\
\mathrm{J} & := {\pazocal{Q}}_{(-\partial_\phi,0)} = a\, m \,, \\
\mathrm{Q}_e & := {\pazocal{Q}}_{(0,-1)} = e \,.
\end{align}
\end{subequations}
Note that this computation in the covariant phase space formalism holds for solutions which are regular outside the event horizon, at least up to the integration surface surrounding the black hole.
In this sense these can be considered as quasi-local quantities.
To do so from the general regular solution~\eqref{Delta_r_reguar}-\eqref{Cs} we restricted the parameter space to avoid the presence of cosmic strings or struts associated a conical defects by properly setting the acceleration parameter $\alpha=eB/m$ and the $C_s$ coefficient as in~\eqref{Cs}, and by considering $\gamma=0$ to remove the Dirac strings. This choice for $\gamma$ implies that the $e$ parameter represents only the electric charge, while the magnetic monopole charge $\mathrm{Q}_m$ of the black hole vanishes.
Also note that the gauge constant of the electric potential has been chosen such that in the null external field the electromagnetic vector potential coincides with the Kerr--Newman one.
Actually the metric parametrization makes apparent that the \emph{external electromagnetic field does not influence the physical charges}~\eqref{eq:charges}, which coincide with the ones of the Kerr--Newman black hole, for $B=0$.

As obtained in Sec.s~\ref{sec:charges} and~\ref{sec:Cs}, since the Bekenstein--Hawking entropy $\mathrm{S}$, the black hole temperature $\mathrm{T}$, and the electrostatic potential on the horizon $\Phi_{H}$ are unaffected by presence of the external electromagnetic Bertotti--Robinson field, we immediately obtain that the Smarr~\cite{Smarr:1972kt} and the first law~\cite{Bardeen:1973gs} of black hole thermodynamics are obviously fulfilled:
\begin{subequations}
\begin{align}
\mathrm{M} & = 2\, \mathrm{T}\, \mathrm{S} + 2\, \omega_H\, \mathrm{J} + \Phi_H\, \mathrm{Q}_{e} \,, \\
\delta \mathrm{M} & = \mathrm{T}\, \delta \mathrm{S}  + \omega_H\, \delta \mathrm{J} + \Phi_H\, \delta {\mathrm{Q}_e} \,.
\end{align}
\end{subequations}
Moreover, for the above reasons, the Christodoulou--Ruffini mass formula~\cite{Christodoulou:1971pcn} is also automatically satisfied
\begin{equation}
\mathrm{M}^2 = \frac{\mathrm{S}}{4\pi} + \frac{\mathrm{Q}_e^2}{2} + \pi \, \frac{\mathrm{Q}_e^4+4\,\mathrm{J}^2}{4\,\mathrm{S}} \,.
\end{equation}
Note that for the regular case under consideration, the computation of the physical charges~\eqref{eq:charges} coincides with the generalized Komar formulae~\cite{Liu:2022wku}.

On the other hand, the thermodynamical quantities we get from our novel parametrization of the black holes in the Bertotti-Robinson background differs from the ones computed in the previous representations \cite{Astorino:2025lih, Hu:2026slp}. That is because the present parametrization is expressly built in order for the integrating constants to coincide with the physical parameters of the black hole, like an analogous approach for the uncharged genuine Kerr--BR in~\cite{Kubiznak:2026uro}. This is one of the main advantages of our representations.

\section{Electromagnetic field lines for the regular spacetime}
\label{sec:diagrams}

Finally, we determine the vectors of the electric and magnetic field, that come from the 1+3 splitting of the spacetime adapted to an observer with 4-velocity $u^\mu$:
\begin{equation}
E^{i} = F^{\mu\nu} u_{\mu}\,e^{i}_{\nu} \,, \qquad
B^{i} = {}^{\star}F^{\mu \nu} u_{\mu}\,e^{i}_{\nu} \,,
\end{equation}
where we choose a ZAMO observer
\begin{equation}
\mathbf{u} = N^{-1} (\partial_t + \omega \partial_\phi) \,, \qquad
N = \sqrt{-(g_{tt}+2\omega\, g_{t\phi} + \omega^2 g_{\phi\phi})}
= \sqrt{\frac{\rho^2\sin^2\theta\Delta_r \Delta_\theta}{(G_2^2\sin^2\theta\Delta_\theta-F_2^2\Delta_r)\Omega^2}} \,,
\end{equation}
with
\begin{equation}
\omega = -\frac{g_{t\phi}}{g_{\phi\phi}}
= \frac{F_1 F_2 \Delta_r - G_1 G_2 \sin^2\theta\Delta_\theta}{F_2^2\Delta_r-G_2^2\sin^2\theta\Delta_\theta} \,,
\end{equation}
and $e^{i}_{\nu}$ is the three-dimensional local Cartesian frame obtained from~\eqref{frame}.
The axial symmetry imposes $E^\phi=0=B^\phi$, while the $r$ and $\theta$ components are in general not zero.

We are interested in plotting the electromagnetic field in the regular 
Kerr--Newman--BR setting (with $\alpha\,m=eB$), thus with $C_s$ defined as in~\eqref{Cs-balanced}, $\alpha$ satisfying the balance condition~\eqref{conical-difference}, and $\gamma=0$ to remove the Dirac strings.
Since $\gamma=0$ implies a zero magnetic charge, see~\eqref{charges-general}, the prominent role is played by the electric field $E^i$, so we only plot its field lines.
In the following, for illustration we present some typical diagrams which show how the electric line forces bend around the hole:
the colors represent the strength of the field, $|E|=\sqrt{E^iE_i}$.
As a general comment, we note that the field lines converge to a point in the upper axis which corresponds to conformal infinity, i.e.~the point defined by $\Omega=0$ when $\theta=0$.

\begin{figure}[H]
\centering    \includegraphics[width=0.6\linewidth]{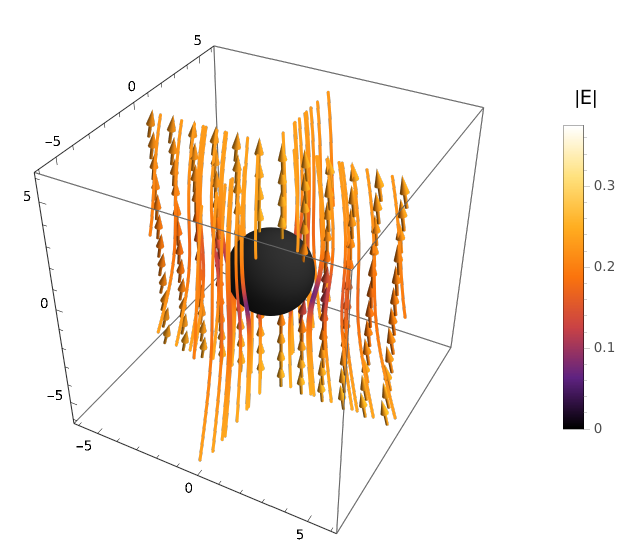}
\caption{The parameters are chosen as $m=1$, $a=1/2$, $e=1/4$, $B=1/4$, $\gamma=0$ and there are no conical singularities.
This situation resembles the diagrams of~\cite{Podolsky:2025tle}, where the background field is slightly deformed by the presence of the black hole.}
\label{fig:stand}
\end{figure}

\begin{figure}[H]
\centering
\includegraphics[width=0.6\linewidth]{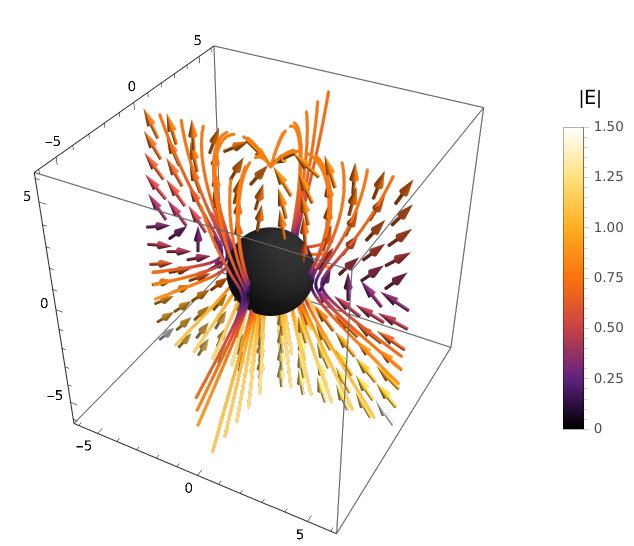}
\caption{The parameters are chosen as $m=1$, $a=1/2$, $e=1/4$, $B=1$, $\gamma=0$, and there are no conical singularities. The external field is strong, and we see that the force lines are bended.}
\label{fig:strongfield1}
\end{figure}

\begin{figure}[H]
\centering
\includegraphics[width=0.6\linewidth]{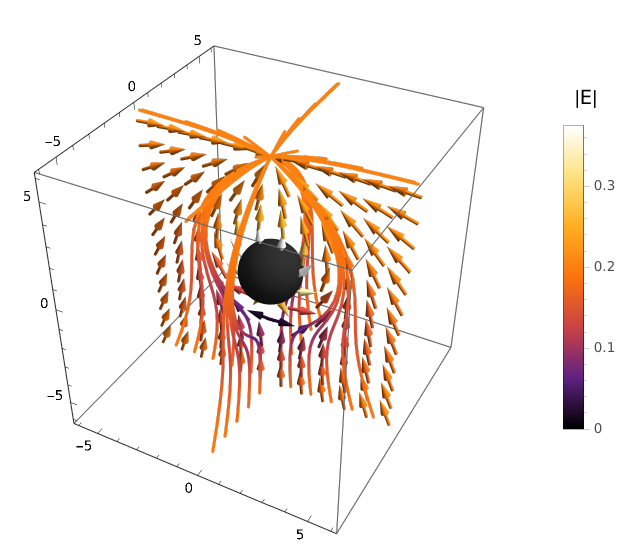}
\caption{The parameters are chosen as $m=1$, $a=1/4$, $e=9/10$, $B=1/4$, $\gamma=0$, and there are no conical singularities. The black hole is close to extremality, and we see that the field lines do not cross the horizon.}
\label{fig:strongcharge}
\end{figure}

\begin{figure}[H]
\centering
\includegraphics[width=0.6\linewidth]{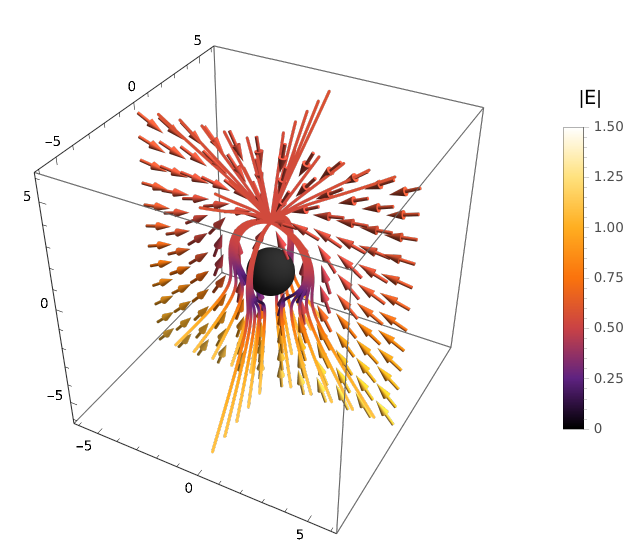}
\caption{The parameters are chosen as $m=1$, $a=1/\sqrt{2}$, $e=1/\sqrt{2}$, $B=1$, $\gamma=0$ in order for the black to be extremal, and such that there are no conical singularities. As can be easily seen, the field lines are fully expelled from the horizon, in accordance with the mentioned Meissner effect.}
\label{fig:extremal}
\end{figure}

Figure~\ref{fig:stand} represents the reference case, with a moderate external field.
The field takes the values $|E|\sim0.20-0.25$ and it is almost uniform:
there is no strong bending because the conformal infinity is located far from the hole. The electric field points along $+z$, and the lines are nearly straight, except around the horizon, where they curve a little bit.
Figure~\ref{fig:strongfield1} represents a strong field $|E|\sim1.2-1.5$:
the field comes back out through the upper hemisphere and runs upward.
The field lines on either side of conformal infinity meet in a cusp there.
In this case the field does not appear to be uniform, since conformal infinity is quite close to the hole.
Finally, in figure~\ref{fig:strongcharge} and figure~\ref{fig:extremal} we depict the cases in which the black hole is close to
extremal and exactly extremal, respectively. As can be seen, in these cases the electromagnetic field lines are expelled
from the black hole horizon due to the Meissner effect,
as explained in section~\ref{sec:nhne}

\section{Conclusions}

In this paper, we have presented a very simple new parametrization of the
Kerr--Newman black hole accelerating in a Bertotti--Robinson electromagnetic field.
The main advantage of this parametrization lies in the fact that the integration constants describing the solution, such as the mass, the angular momentum, and the charge, are exactly the respective physical parameters of the spacetime.
This results in a clear and
straightforward identification of all the possible subcases, in particular of the elusive non-twisting Reissner--Nostr\"{o}m accelering black hole  in a Bertotti--Robinson spacetime, and in the fact that the geometrical quantities and the positions of the black hole horizons are unaffected by the presence of the external Bertotti--Robinson field, and of the acceleration.
In particular, in this new parametrization, the thermodynamic description of the system is exactly that of the standard Kerr--Newman black hole.
These results point to the nontrivial conclusion that all the extra parameters besides the mass, the charge, and the angular momentum are not intrinsically related to the black hole, but rather to the background in which it is immersed or, in other words, to the spacetime boundary conditions.
Moreover, the condition for the spacetime to be free of conical defects is exactly that the mass of the black hole times its acceleration must be equal to the black hole charge times the value of the external electromagnetic field. This is exactly the classical Newton's law for a charged particle accelerating in an electromagnetic field.

The solution presented in this paper naturally also contains the static Reissner--Nordstr\"{o}m black hole in a Bertotti--Robinson background, constructed by Alekseev with the monodromy transform approach. This strongly suggests that all type~$D$ solutions with a Bertotti--Robinson electromagnetic field belong to the same family, independently of the solution-generating technique used to obtain them.

Finally, we want to stress that, since this new parametrization is remarkably simpler than the previous ones, it turns out to be particularly useful for computational purposes and related astrophysical applications.
In particular these coordinates are convenient in the proximity of the black hole horizon.

As future extensions, it would be interesting to introduce additional parameters into this class of solutions, such as the swirling, NUT, or Melvin ones, and combinations thereof.
\newline

\noindent \emph{Note added}:
During the final stage of preparation of this manuscript a new interesting paper appeared on the arXiv~\cite{Hong:2026xxx} with partial overlapping with our results.

\acknowledgments

A.D.~would like to thank Sergio Luigi Cacciatori for useful discussions related to the topics of this paper.
M.A., A.D.~and A.V.~are grateful to the Charles University for hospitality in Prague during the preparation of the draft of this paper.
This work was supported by the Czech Science
Foundation Grant No. GA\v{C}R 26-22381S, by the
Charles University Grant No. GAUK 260325, and partially also by INFN.

\end{document}